\documentclass[12pt]{article}

\usepackage[utf8]{inputenc}
\usepackage{latexsym, graphicx}
\usepackage{amsmath,amsfonts,amssymb}
\usepackage{slashed}
\usepackage{cancel}
\usepackage{mathrsfs}
\usepackage{tensor}
\usepackage{xcolor}
\usepackage{braket}
\usepackage{tikz}
\usetikzlibrary{decorations.markings,decorations.pathmorphing}
\usepackage{cite}
\usepackage[colorlinks=true,linkcolor=blue,citecolor=blue,urlcolor=blue,filecolor=black]{hyperref}

\renewenvironment{thebibliography}[1]{
  \begin{oldthebibliography}{#1}
    \setlength{\itemsep}{2pt}
    \setlength{\parskip}{2pt}
}
{
  \end{oldthebibliography}
}

\numberwithin{equation}{section}

\newcommand*{\scri}{\ensuremath{\mathscr{I}}}

\newcommand*{\dd}{\mathop{}\!d}

\newcommand*{\x}{\textbf{x}}

\newcommand*{\cE}{\mathcal{E}}

\newcommand*{\hdelta}{\hat{\delta}}

\begin{document}

\begin{titlepage}
  \thispagestyle{empty}

\begin{flushright}
\end{flushright}

\vskip1cm

\begin{center}
{\Large\textbf{Time-resolved energy detectors at null infinity}}

\vskip1cm

\centerline{Kevin Nguyen}

\vskip1cm

{\it{Universit\'e Libre de Bruxelles and International Solvay Institutes,\\ ULB-Campus Plaine
CP231, 1050 Brussels, Belgium}}\\
\vskip 1cm
{kevin.nguyen2@ulb.be}

\end{center}

\vskip1cm

\begin{abstract}
We initiate a study of local energy measurements at future null infinity within particle scattering theory. Building upon the KMOC formalism, we consider the scattering of two massive wavepackets and express the expectation value of the energy detector in terms of scattering amplitudes. We decompose it into the energy flux of the classical radiation field and a contribution from quantum fluctuations. Unlike its time-integrated counterpart, this local energy detector is not diagonal on momentum eigenstates: besides an elastic part, it receives contributions associated with the emission of collinear pairs of massless particles. As an illustration of the general formalism, we consider the scattering of charged particles in scalar electrodynamics. We obtain the classical reading of the time-resolved energy detector in closed form at $O(e^6)$. At $O(e^4)$, the detector reading is entirely given by the collinear quantum pair-emission contribution which, although suppressed in the classical limit, dominates at weak coupling and yields a locally negative energy flux.
\end{abstract}

\end{titlepage}

{\hypersetup{linkcolor=black}
  \tableofcontents
}

\section{Introduction}
\label{sec:intro}

Asymptotic observables provide a natural bridge between quantum field theory and experimental measurements. A prominent class is given by detector operators, which model idealized calorimeters placed at future null infinity $\scri^+$. The standard energy detector, in particular, measures the energy carried by radiation in a given direction, integrated over all times \cite{Sveshnikov:1995vi,Korchemsky:1997sy,Hofman:2008ar}. Its correlation functions define event shapes, which have been studied extensively in conformal field theories and in weakly-coupled gauge theories \cite{Hofman:2008ar,Belitsky:2013xxa,Kravchuk:2018htv,Kologlu:2019mfz,Caron-Huot:2022eqs}; see also the review \cite{Moult:2025nhu}. Integration over retarded time plays a key role in the standard construction: it makes the energy detector commute with spacetime translations and diagonal on momentum eigenstates, and it ensures its positivity, as expressed by the averaged null energy condition \cite{Faulkner:2016mzt,Hartman:2016lgu}.

Detector operators have also become useful in characterizing the infrared properties of gauge theories and gravity. Examples include generalized energy detectors transforming as celestial primaries \cite{Hu:2022txx,Hu:2023geb,Gonzalez:2025ene}, memory and energy-memory correlators constrained by Ward identities of asymptotic symmetries \cite{Moult:2025njc,Herrmann:2026kue,Diaz:2026yef,Oertel:2026wsm}, memory detectors over finite intervals of retarded time \cite{Oertel:2026oqv}, and the late-time Bondi mass aspect detecting massive particles \cite{Melton:2026tdw}. These operators are either integrated over retarded time, or localized at its endpoints. In contrast, the aim of the present work is to initiate the study of a local energy detector which resolves the energy flux in retarded time at each point of $\scri^+$, in the context of scattering theories.

In parallel, the study of the gravitational two-body problem has motivated the development of methods extracting classical observables from scattering amplitudes. In the formalism of Kosower, Maybee and O'Connell (KMOC) \cite{Kosower:2018adc,Kosower:2022yvp}, classical observables are expressed as expectation values of quantum operators in suitably localized wavepacket states. This approach has been applied to the evaluation of the impulse and the radiated momentum \cite{Kosower:2018adc}, as well as to the waveform measured at null infinity \cite{Cristofoli:2021vyo}, and is part of a broader classification of inclusive asymptotic observables \cite{Caron-Huot:2023vxl}. The observables considered so far are either integrated over time, such as the radiated momentum, or linear in the radiation field, such as the waveform. 

In this paper, we consider an observable which is neither integrated over time nor linear in the field: the \textit{time-resolved}, or \emph{local} energy detector, which measures the energy flux locally at $\scri^+$. 
Its Fourier transform with respect to retarded time is essentially the $\omega$-deformed energy detector introduced in \cite{Korchemsky:2021okt} and mostly investigated in the context of conformal field theories. Here, we study this time-domain counterpart in scattering theories involving massive particles. We determine the action of the local energy detector on asymptotic states, and express its expectation value in terms of scattering amplitudes. We then identify the conditions under which it reduces to the classical energy flux, following the KMOC methodology. Finally, we exhibit new features that have no counterpart for the common time-integrated detectors. Our main findings are the following:
\begin{itemize}
\item The local energy detector is not diagonal on momentum eigenstates. Besides an elastic part, which shifts the frequency of massless particles aligned with the detector, it contains terms creating and annihilating collinear pairs of massless particles of opposite helicities (Section~\ref{sec:detector}). Furthermore, it injects a null momentum between bra and ket states, which plays a central role in evaluating its expectation values.

\item Building upon the KMOC formalism, we express the detector reading in a two-particle wavepacket state in terms of exclusive and inclusive cut combinations of scattering amplitudes (Section~\ref{sec: one-point}). The detector reading decomposes exactly into the energy flux of the mean radiation field, determined by the waveform, and a contribution from the quantum fluctuations of the radiation field, and we discuss the conditions under which it reduces to the energy flux of the classical waveform. 

\item While the elastic part of the reading is positive, the pair-emission part integrates to zero over retarded time. As a consequence, the local energy flux becomes negative over some range of retarded time whenever pair emission dominates, in accordance with the general non-positivity of local energy densities in quantum field theory \cite{Epstein:1965zza,Ford:1978qya,Ford:1996er,Kontou:2020bta}, but in contrast to the positivity of the time-integrated detector.

\item For the scattering of charged particles in scalar electrodynamics (Section~\ref{sec:sQED}), we obtain the classical reading at $O(e^6)$ in closed form, from the Liénard--Wiechert fields of the two charges moving along their perturbed trajectories. In addition, we show that the corresponding time-domain waveform agrees with the frequency-domain result of \cite{Cristofoli:2021vyo} obtained from KMOC amplitude evaluation. The classical reading is positive and resolves in retarded time the bursts of radiation emitted by each particle.

\item The detector reading nevertheless starts at $O(e^4)$, where it is entirely given by the pair-emission term. This contribution is a quantum effect, suppressed by $\hbar/Q^2 \ll 1$ relative to the classical energy flux when the charge $Q$ is macroscopic. However, it dominates at weak coupling, where it yields a locally negative energy flux. Its late-time tail is controlled by the electromagnetic memory through the soft photon theorem.
\end{itemize}

The paper is organized as follows. In Section~\ref{sec:setup}, we set up our conventions for momentum states, wavepackets and massless kinematics in flat Bondi coordinates. In Section~\ref{sec:detector}, we define the local energy detector and study its properties, including its frequency representation and its relation to standard light-ray operators. In Section~\ref{sec: one-point}, we compute its expectation value in terms of scattering amplitudes and discuss its classical limit. In Section~\ref{sec:sQED}, we apply this framework to the scattering of two massive charged scalars, first deriving the classical reading at $O(e^6)$, and then the quantum pair-emission contribution at $O(e^4)$. We conclude in Section~\ref{sec:conclusion} with a discussion of future directions, including the extension to gravitational scattering.

\section{Setup and conventions}
\label{sec:setup}

We work in four spacetime dimensions and mostly-plus signature; the generalization of Sections~\ref{sec:setup} to~\ref{sec: one-point} to arbitrary dimensions is straightforward. Until Section~\ref{sec:classical}, $\hbar$ is kept explicit only in the wavefunction phases; the full $\hbar$ counting needed for the classical limit is restored there, following \cite{Kosower:2018adc}.

\subsection*{Momentum states and amplitudes}

The on-shell phase-space measure for a particle of mass $m$ is
\begin{equation}
\label{integral measure}
[d^3p] \equiv \frac{d^4 p}{(2\pi)^3}\; \delta_+ (p^2+m^2) = \frac{d^3 \vec p}{(2\pi)^3\, 2 p^0}\,,
\end{equation}
with
\begin{equation}
\label{delta+}
\delta_+(p^2+m^2)\equiv \Theta(p^0)\,\delta(p^2+m^2)\,.
\end{equation}
Correspondingly, we define the Lorentz-invariant delta function on the mass-shell,
\begin{equation}
\label{mass shell delta function}
\hdelta (p-p')\equiv (2\pi)^3\, 2 p^0\, \delta^{(3)}(\vec p-\vec p\,')\,,
\end{equation}
so that
\begin{equation}
\int [d^3 p]\, \hdelta(p-p') f(p)=f(p')\,,
\end{equation}
for any function $f(p)$ defined over the mass-shell.

Creation and annihilation operators are normalized as
\begin{equation}
\label{eq:CCR}
\left[a(p),a^\dagger(p')\right]=\hdelta(p-p')\,,
\end{equation}
with $|p\rangle = a^\dagger(p)|0\rangle$ the standard one-particle momentum state. As usual, the S-matrix can be written
\begin{equation}
S=1+i T\,,
\end{equation}
and scattering amplitudes are defined with respect to the transfer matrix $T$,
\begin{equation}
\label{eq:amplitude}
{}_{\rm in}\langle p_1'\ldots p_m'|\,T\,|p_1\ldots p_n\rangle_{\rm in} = \mathcal{A}(p_1\ldots p_n\to p_1'\ldots p_m')\; (2\pi)^4\, \delta^{(4)}\left(\Sigma_a\, p_a-\Sigma_b\, p_b'\right)\,,
\end{equation}
with bras and kets belonging to the Hilbert space of incoming asymptotic particles.

\subsection*{Physical wavepackets}
Normalizable states are wavepackets of momentum states. They are built from tensor products of single-particle wavepackets of the form
\begin{equation}
\label{eq:wavepacket}
|\phi \rangle_{\rm in}= \int [d^3p]\, \phi(p)\, |p\rangle_{\rm in}\,, \qquad {}_{\rm in}\langle \phi |\phi \rangle_{\rm in}=\int [d^3 p]\, |\phi(p)|^2 < \infty\,.
\end{equation}
Following \cite{Kosower:2018adc}, in specific applications we will consider an incoming state of two massive particles, with masses $m_1,m_2$, prepared in the far past and centered on the unperturbed classical trajectories
\begin{equation}
\label{eq:trajectories}
X_1^\mu(s)=b^\mu+v_1^\mu\, s\,, \qquad X_2^\mu(s)=v_2^\mu\, s\,, \qquad v_1^2=v_2^2=-1\,.
\end{equation}
The \textit{impact parameter} $b^\mu$ is a spacelike vector satisfying $v_1\cdot b=v_2\cdot b=0$, so that $\sqrt{b^2}$ is the distance of closest approach between the two undeflected trajectories. This situation is modeled by the initial state
\begin{equation}
\label{eq:instate}
|\psi\rangle_{\rm in} = \int [d^3 p_1]\, [d^3 p_2]\; \phi_1(p_1)\,\phi_2(p_2)\; e^{-i b\cdot p_1/\hbar}\, |p_1\, p_2\rangle_{\rm in}\,.
\end{equation}
The phase $e^{-ib\cdot p_1/\hbar}$ is the eigenvalue of $e^{-i b \cdot P_1}$ acting on $|p_1\rangle$, which translates particle~1 by the spacelike vector $b^\mu$. The single-particle wavefunctions $\phi_a(p_a)$ are taken to be real, and normalized to unity,
\begin{equation}
\int [d^3 p_a]\, \phi_a(p_a)^2 = 1\,,
\end{equation}
so that ${}_{\rm in}\langle\psi|\psi\rangle_{\rm in}=1$. This also implies that the wavefunctions $\phi_a$ have dimension of inverse energy. In addition, they are required to satisfy the following conditions \cite{Kosower:2018adc}:
\begin{enumerate}
\item The wavepacket spreads in position space, which we take of common size $\ell_w$ for simplicity, are much larger than the Compton wavelengths $\ell_{c,a}\equiv \hbar/m_a$ of the particles, but much smaller than the impact parameter,
\begin{equation}
\label{eq:goldilocks}
\ell_{c,a}\ll\ell_w\ll\sqrt{b^2}\,.
\end{equation}
The parameters controlling the classicality of the wavepackets are thus
\begin{equation}
\xi_a \equiv\left(\frac{\ell_{c,a}}{\ell_{w}}\right)^2 \ll 1 \,.
\end{equation}

\item The mean momenta reproduce the classical ones,
\begin{equation}
\label{eq:peaking}
\langle P_a^\mu \rangle\equiv \int [d^3 p_a]\; p_a^\mu\, \phi_a(p_a)^2 = m_a\, v_a^\mu+ O(\xi_a)\,.
\end{equation}

\item The momentum variance vanishes in the classical limit,
\begin{equation}
\label{eq:spread}
\langle P_a^2\rangle-\langle P_a\rangle^2=O(m_a^2\,\xi_a)\,.
\end{equation}
At finite $\xi_a$, the variance cannot vanish, as required by the uncertainty principle for a wavepacket localized on the scale $\ell_w$.
\end{enumerate}
Although the classical detector reading does not depend on its detailed form, a simple choice of wavefunction satisfying all the conditions above is given by \cite{Kosower:2018adc}
\begin{equation}
\label{eq:linexp}
\phi_a(p_a)=\frac{\mathcal{N}_a}{m_a}\,\exp\!\left(\frac{p_a\cdot v_a}{m_a\,\xi_a}\right),
\end{equation}
with $\mathcal{N}_a$ fixed by normalization. Since $p_a\cdot v_a\le -m_a$, it is peaked at $p_a=m_av_a$.

\subsection*{Null infinity and massless kinematics}

We cover four-dimensional Minkowski spacetime $\mathbb{M}$ with \emph{flat Bondi coordinates} $(u,r,x^i)$. The transformation from cartesian coordinates $X^\mu$ is compactly given as
\begin{equation}
\label{Bondi coordinates}
X^\mu = u\, n^\mu + r\, q^\mu(\vec x)\,,
\end{equation}
written in terms of the null vectors
\begin{equation}
q^\mu(\vec x)=\frac{1}{\sqrt 2}\left(1+\vec x^{\,2},\,2\vec x,\,1-\vec x^{\,2}\right)\,, \qquad n^\mu=\frac{1}{\sqrt 2}\left(1,0,0,-1\right)\,,
\end{equation}
that satisfy
\begin{equation}
\label{eq:nq}
n\cdot q(\vec x)=-1\,, \qquad q(\vec x)\cdot q(\vec y)=-|\vec x-\vec y|^2\,, \qquad \partial_i q\cdot\partial_j q=2\delta_{ij}\,.
\end{equation}
The null vector $q^\mu(\vec x)$ points along the direction labeled by the real stereographic coordinates $\vec x$ on the celestial sphere $\mathbb{S}^2$. The point at infinity in the stereographic plane corresponds to the direction of $n^\mu$, since $q^\mu(\vec x)/\vec x^{\,2}\to n^\mu$ as $|\vec x|\to\infty$. In these coordinates, the Minkowski metric takes the simple form
\begin{equation}
\label{eq:flatBondimetric}
ds^2=\eta_{\mu\nu}\,dX^\mu dX^\nu=-2\,du\,dr+2r^2\delta_{ij}\,dx^idx^j\,.
\end{equation}
This is a Bondi metric with flat representative $\gamma_{ij}=2\delta_{ij}$ in the conformal class of the celestial sphere. Inverting the coordinate transformation \eqref{Bondi coordinates} yields
\begin{equation}
\label{inverse coord transf}
r=-n\cdot X\,, \qquad u=-q(\vec x)\cdot X\,.
\end{equation}
The first equation shows that the flat Bondi coordinates cover $\mathbb{M}$ except for the null hyperplane $n\cdot X=0$, which is reached as $|\vec x|\to\infty$. The second equation shows that the retarded time $u$ differs from the often used retarded time $u_{\rm round}\equiv T-|\vec X|$. At large distances, they only differ by a conformal factor, $u\approx q^0(\vec x)\,u_{\rm round}$. Relatedly, $2 \delta_{ij}\,dx^idx^j=(q^0)^2\,d\Omega^2$ with $d\Omega^2$ the unit round metric. More details may be found in \cite{Donnay:2022wvx,Nguyen:2025zhg}.

\begin{figure}[t]
\centering
\begin{tikzpicture}[scale=1.1,>=stealth,
  midarrow/.style={postaction={decorate},decoration={markings,mark=at position #1 with {\arrow{>}}}},
  midarrow/.default=0.55]
  \coordinate (ip) at (0,3);  \coordinate (im) at (0,-3);
  \coordinate (iR) at (3,0);  \coordinate (iL) at (-3,0);
  \draw (ip)--(iR)--(im)--(iL)--cycle;
  \node[above] at (ip) {\small $i^+$};
  \node[below] at (im) {\small $i^-$};
  \node[right] at (iR) {\small $i^0$};
  \node[left]  at (iL) {\small $i^0$};
  \node at (-1.95,1.55) {$\scri^+$};
  \node at (-1.95,-1.55) {$\scri^-$};
  \draw (-3,0) arc[start angle=180,end angle=360,x radius=3,y radius=0.35];
  \draw[dashed] (-3,0) arc[start angle=180,end angle=0,x radius=3,y radius=0.18];
  \draw (-0.8,2.2) arc[start angle=180,end angle=360,x radius=0.8,y radius=0.13];
  \draw[dashed] (-0.8,2.2) arc[start angle=180,end angle=0,x radius=0.8,y radius=0.07];
  \draw[blue,->] (-0.25,2.08) to[bend right=50] (-1.2,2.6) node[left] {$\mathbb{S}^2_u$};
  \draw[blue,midarrow=0.75] (-1.5,-1.5) -- (1.5,1.5);
  \node[blue,above left] at (0.75,0.75) {\small $r$};
  \draw[blue,midarrow] (2.95,1.0) -- (1.45,2.5);
  \node[blue,above right] at (2.2,1.75) {\small $u$};
\end{tikzpicture}
\caption{Penrose diagram of Minkowski spacetime. Lines of constant $(u,\vec x)$ are complete null geodesics with affine parameter $r\in\mathbb{R}$. Future null infinity $\scri^+$ is a null surface obtained in the limit $r\to\infty$. The celestial sphere $\mathbb{S}^2_u$, covered by stereographic coordinates $\vec x$, is a cut of $\scri^+$ at constant retarded time $u$.}
\label{fig:penrose}
\end{figure}
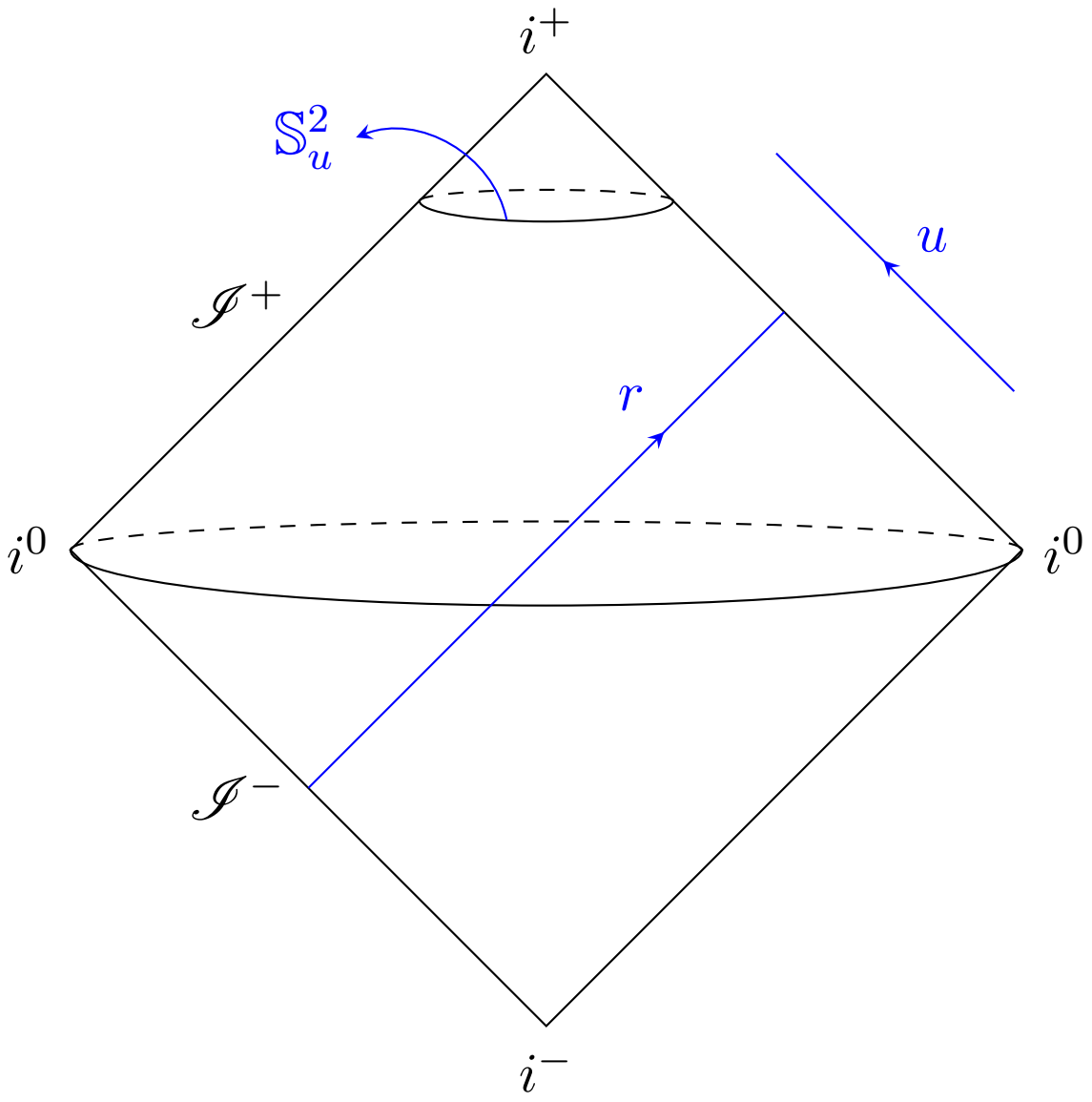

\paragraph{Null infinity.} Lines of constant $(u,\vec x)$ are complete null geodesics $X^\mu(r)=u\,n+r\,q(\vec x)$ with $r$ playing the role of affine parameter. They connect past null infinity $\scri^-$ as $r\to-\infty$ to future null infinity $\scri^+$ as $r\to+\infty$ as depicted in Figure~\ref{fig:penrose}. Surfaces of constant $u$ are null cones with apex at $X^\mu=u\,n^\mu$. Future null infinity may therefore be viewed as the space of these null geodesics labeled by $\x=(u,\vec x)$, i.e.,
\begin{equation}
\label{eq:scri}
\scri^+=\big\{\x=(u,\vec x)\big\}\simeq\mathbb{R}\times\mathbb{S}^2\,,
\end{equation}
the stereographic plane being completed by the point at infinity. From the perspective of Penrose's conformal compactification \cite{Penrose:1962ij,Penrose:1965am}, future null infinity $\scri^+$ is endowed with a conformal class of degenerate metrics, with flat representative
\begin{equation}
\label{degenerate metric}
ds^2_{\scri^+}=0\, \dd u^2+2\, \delta_{ij} \dd x^i \dd x^j\,.
\end{equation}
It therefore provides an example of \textit{conformal carrollian geometry}. See \cite{Nguyen:2022zgs,Nguyen:2025zhg} for a complete geometrical description in the context of asymptotically flat gravity. Let us also note that a spacetime translation $X^\mu\to X^\mu+a^\mu$ acts on $\scri^+$ as
\begin{equation}
\label{eq:translation}
u \to u - a\cdot q(\vec x)\,,
\end{equation}
which directly follows from \eqref{inverse coord transf}.

\paragraph{Null momenta and polarizations.} The momentum of a massless particle may be parametrized by a positive frequency $\omega>0$ and a point $\vec x$ on the celestial sphere,
\begin{equation}
\label{null momentum param}
k^\mu = \omega\, q^\mu(\vec x)\,.
\end{equation}
In these variables, the invariant integral measure \eqref{integral measure} and the invariant delta function \eqref{mass shell delta function} read
\begin{equation}
\label{eq:dPhimassless}
[d^3k] = \frac{\omega\, d\omega\, d^2\vec x}{(2\pi)^3}\,, \qquad \hdelta(k-k')=(2\pi)^3\, \omega^{-1}\, \delta(\omega-\omega')\, \delta^{(2)}(\vec x-\vec x\,')\,.
\end{equation}
A convenient orthonormal frame transverse to $q^\mu$ and $n^\mu$ is given by
\begin{equation}
\label{eq:frame}
\varepsilon_i^{\,\mu}(\vec x)\equiv\frac{1}{\sqrt 2}\,\partial_i q^\mu(\vec x)\,, \qquad \varepsilon_i\cdot \varepsilon_j=\delta_{ij}\,,\qquad \varepsilon_i\cdot q=\varepsilon_i\cdot n=0\,.
\end{equation}
These may be used to build polarization vectors $\varepsilon^{(\pm)\mu}$ of definite helicity, transverse to \eqref{null momentum param} and satisfying the light-cone gauge condition $\varepsilon \cdot n=0$,
\begin{equation}
\label{polarization vector}
\varepsilon^{(\pm)\mu}(\vec x)=\frac{1}{\sqrt2}\left(\varepsilon_1^{\,\mu}\pm i\, \varepsilon_2^{\,\mu}\right)\,.
\end{equation}
In particular, they satisfy
\begin{equation}
\varepsilon^{(\pm)}\cdot\varepsilon^{(\pm)}=0\,,\qquad \varepsilon^{(+)}\cdot\varepsilon^{(-)}=1\,,\qquad \varepsilon^{(\pm)*}=\varepsilon^{(\mp)}\,.
\end{equation}
The polarization tensors for gravitons are simply given by $\varepsilon^{(\pm)}_{\mu\nu}=\varepsilon^{(\pm)}_\mu\varepsilon^{(\pm)}_\nu$.

\section{The local energy operator}
\label{sec:detector}
Following standard scattering theory, we assume that particles are asymptotically free, so that the asymptotic Hilbert space is the standard multi-particle Fock space. This allows us to define the asymptotic energy operator using the free theory, and then export it to interacting theories. Of course, it is well known that this assumption fails in theories with long-range interactions, resulting in infrared divergences beyond tree level \cite{Weinberg:1965nx}. We will not address this issue here, and only return to it in the discussion section.

\emph{Definition.} Let $T_{\mu\nu}$ be the stress tensor of a free massless field in $\mathbb{M}$, and let $:T_{\mu\nu}:$ be its normal ordering. We define the local energy detector as the pullback to $\scri^+$ of the component $:T_{uu}:$ in flat Bondi coordinates \eqref{Bondi coordinates}, rescaled by a factor $r^{2}$ before taking the limit $r \to \infty$. Since $\partial_u X^\mu=n^\mu$, this may be written
\begin{equation}
\label{energy operator}
\cE(\x)\equiv \lim_{r\to\infty} r^2\, n^\mu n^\nu\, :T_{\mu\nu}(u\,n+r\,q(\vec x)): \qquad \quad  \x=(u, \vec x)\,.
\end{equation}
Massive fields decay faster than any power of $r$ in this limit and hence do not contribute, so $\cE(\x)$ acts trivially on the massive sector. 

Let us consider the example of the free Maxwell field, starting from its expansion in creation and annihilation operators,
\begin{equation}
\label{eq:Amodes}
A_\mu(X)=\sum_{\eta=\pm}\int[d^3k]\left(a_\eta(k)\,\varepsilon^{(\eta)}_\mu(\vec x_k)\,e^{ik\cdot X}+a^\dagger_\eta(k)\,\varepsilon^{(\eta)}_\mu(\vec x_k)^*\,e^{-ik\cdot X}\right).
\end{equation}
The sum is over helicities, $k^\mu=\omega_k\, q^\mu(\vec x_k)$ as in \eqref{null momentum param}, and the polarization vectors are given in \eqref{polarization vector}. We then use flat Bondi coordinates \eqref{Bondi coordinates} for the spacetime point and take the limit $r \to \infty$. This can be done with the stationary phase approximation, where the $\vec x_k$ integral localizes at $\vec x_k=\vec x$, with the result \cite{Nguyen:2025zhg}
\begin{equation}
\label{asymptotic expansion Amu}
A_\mu(X)=r^{-1} A_\mu^{(1)}(\x)+O(r^{-2})\,,
\end{equation}
with
\begin{equation}
\label{A (1)}
A_\mu^{(1)}(\x)=-\frac{i}{8\pi^2} \sum_{\eta=\pm}\int_0^\infty d\omega  \left[a_\eta(\omega q(\vec x))\,\varepsilon^{(\eta)}_\mu(\vec x) \,e^{-i\omega u}-{\rm h.c.}\right]\,.
\end{equation}

Let us note that the field $A^{(1)}_\mu$ is secretly a \textit{carrollian conformal field}. To see this more explicitly, one can adopt the real polarizations \eqref{eq:frame} such that the two photon polarizations correspond to the two coordinate components $O_i(\x)\equiv \varepsilon_i^\mu A^{(1)}_\mu(\x)$, which transform under Poincaré symmetries as a carrollian primary vector field of scaling dimension $\Delta=1$. See \cite{Nguyen:2025zhg} for more details. Here, we will keep the cartesian index $\mu$, even though the field $A^{(1)}_\mu(\x)$ only contains the two independent degrees of freedom $O_i(\x)$. Let us also note here that $\cE(\x)$ transforms as a carrollian conformal scalar field of scaling dimension $\Delta=4$. This is precisely the weight for which the radiated momentum \eqref{eq:Kmu} below transforms as a four-vector.

The asymptotic expression \eqref{asymptotic expansion Amu} can be plugged into the Maxwell stress tensor
\begin{equation}
\label{T Maxwell}
T_{\mu\nu}=F_{\mu\alpha}F_\nu{}^\alpha-\frac14\,\eta_{\mu\nu}\,F_{\alpha\beta}F^{\alpha\beta}\,,
\end{equation}
in order to evaluate \eqref{energy operator}. Since $\partial_\mu u=-q_\mu(\vec x)$, while derivatives along $r$ and $\vec x$ are subleading, the field strength is
\begin{equation}
\label{F Maxwell}
F_{\mu\nu}=r^{-1}\left(q_\nu\,\partial_u A^{(1)}_\mu-q_\mu\,\partial_u A^{(1)}_\nu\right)+O(r^{-2})\,.
\end{equation}
We insert \eqref{F Maxwell} into \eqref{T Maxwell} and use $q^2=0$ and $q\cdot\varepsilon^{(\pm)}=0$. Then $F_{\alpha\beta}F^{\alpha\beta}=O(r^{-3})$, and only one term survives, namely
\begin{equation}
\label{eq:Tnulldust}
T_{\mu\nu}(X)=\frac{q_\mu q_\nu}{r^2}\;\partial_u A^{(1)}_\alpha\,\partial_u A^{(1)\alpha}+O(r^{-3})\,.
\end{equation}
This is the stress tensor of null dust moving along $q^\mu(\vec x)$, as can be expected for radiation. Since $(n \cdot q)^2=1$, the definition \eqref{energy operator} yields
\begin{equation}
\label{E Maxwell}
\cE(\x)=\,:\partial_u A^{(1)}_\mu(\x)\,\partial_u A^{(1)\mu}(\x):\,\,.
\end{equation}
Inserting the mode expansion \eqref{A (1)} then yields
\begin{equation}
\label{E split}
\cE(\x)=\frac{1}{32\pi^4}\left(\cE^{\rm el}(\x)+\cE^{\rm cr}(\x)+\cE^{\rm cr}(\x)^\dagger\right)\,,
\end{equation}
which is split according to
\begin{align}
\label{E elastic}
\cE^{\rm el}(\x)&=\sum_{\eta}\int_0^\infty d\omega_1\, \omega_1 \int_0^\infty d\omega_2\, \omega_2\; e^{i(\omega_1-\omega_2)u}\; a^\dagger_\eta(\omega_1 q)\, a_\eta(\omega_2 q)\,,\\
\label{E creation}
\cE^{\rm cr}(\x)&=\frac12\sum_{\eta}\int_0^\infty d\omega_1\, \omega_1 \int_0^\infty d\omega_2\, \omega_2\; e^{i(\omega_1+\omega_2)u}\; a^\dagger_\eta(\omega_1 q)\, a^\dagger_{-\eta}(\omega_2 q)\,,
\end{align}
with $q=q(\vec x)$. These two operators are different in nature. The \emph{elastic} energy operator $\cE^{\rm el}(\x)$ preserves the number of particles, their helicity and their direction. The \emph{creation} operator $\cE^{\rm cr}(\x)$ creates two collinear quanta directed along $q^\mu(\vec x)$ of opposite helicities. They carry no net helicity.

The same analysis applies to massless fields of arbitrary integer spin. For gravitons for instance, \eqref{E Maxwell} is replaced by $\cE(\x)= :N_{\mu\nu} N^{\mu\nu}:$,
where $N_{\mu\nu}(\x)$ is the News tensor encoding gravitational radiation at $\scri^+$; see \cite{Nguyen:2025zhg}. The formulae \eqref{E split} and \eqref{E elastic}--\eqref{E creation} remain valid, up to normalization, with the understanding that the summation runs over the appropriate helicity labels $\eta$. For photons and gravitons, the two terms in the helicity sum of \eqref{E creation} are actually equal. For real massless scalars, the sum reduces to a single term.

\paragraph{Total four-momentum.} A massless quantum reaching $\scri^+$ in the direction $\vec x$ on the sky with frequency $\omega$ carries four-momentum $\omega\, q^\mu(\vec x)$. The total radiated four-momentum $K^\mu$ is therefore obtained by integrating the local energy density \eqref{energy operator} against $q^\mu(\vec x)$, the same vector that controls the action \eqref{eq:translation} of translations on $\scri^+$. With the area element $\sqrt\gamma\, d^2\vec x \dd u=2\,d^2\vec x \dd u$ of the metric \eqref{degenerate metric}, the energy-momentum flux $K^\mu$ through $\scri^+$ reads
\begin{equation}
\label{eq:Kmu}
K^\mu\equiv 2\int d^2\vec x\; q^\mu(\vec x) \int_{-\infty}^{\infty} du\; \cE(\x) = \sum_{\eta}\int [d^3 k]\; k^\mu\, a^\dagger_\eta(k)\, a_\eta(k)\,,
\end{equation}
where the sum runs over all massless species and helicities. This only receives contributions from the elastic operator \eqref{E elastic}, while the pair-creation term \eqref{E creation} drops out due to the $u$-integral.

\paragraph{Frequency representation.} The local energy detector $\cE(\x)$ is related to the $\omega$-\textit{deformed} energy detector introduced in \cite{Korchemsky:2021okt}, through Fourier transform with respect to the retarded time $u$, i.e.,
\begin{equation}
\label{eq:Fourier}
\tilde\cE(\Omega,\vec x)\equiv \int_{-\infty}^{\infty} du\; e^{-i\Omega u}\, \cE(u,\vec x)\,, \qquad \cE(u,\vec x)=\int_{-\infty}^\infty \frac{d\Omega}{2\pi}\; e^{i\Omega u}\, \tilde\cE(\Omega,\vec x)\,.
\end{equation}
Applying the Fourier transform to the individual terms in \eqref{E split}--\eqref{E creation} separately, we obtain
\begin{equation}
\label{tilde E split}
\tilde \cE(\Omega,\vec x)=\frac{1}{16\pi^3}\left[\tilde \cE^{\rm el}(\Omega,\vec x)+\tilde \cE^{\rm cr}(\Omega, \vec x)+\tilde \cE^{\rm cr \dagger}(\Omega, \vec x)\right]\,,
\end{equation}
with
\begin{align}
\tilde\cE^{\rm el}(\Omega,\vec x)&=\sum_\eta \int_0^\infty d\omega\; \omega\,(\omega+\Omega)\, \Theta(\omega+\Omega)\; a^\dagger_\eta\big((\omega+\Omega) q\big)\, a_\eta(\omega q)\,,\\
\label{E cr Omega}
\tilde\cE^{\rm cr}(\Omega,\vec x)&=\frac{\Theta(\Omega)}{2} \sum_\eta\int_0^\Omega d\omega\; \omega\,(\Omega-\omega)\; a^\dagger_\eta(\omega q)\, a^\dagger_{-\eta}\big((\Omega-\omega) q\big)\,,\\
\tilde\cE^{\rm cr \dagger}(\Omega,\vec x)&=\frac{\Theta(-\Omega)}{2}\sum_\eta\int_0^{-\Omega} d\omega\; \omega\,(-\Omega-\omega)\; a_\eta(\omega q)\, a_{-\eta}\big((-\Omega-\omega) q\big)\,.
\end{align}
We should stress that $\tilde\cE^{\rm cr \dagger}(\Omega,\vec x)\neq \tilde\cE^{\rm cr}(\Omega,\vec x)^\dagger$, as it denotes the Fourier transform of $\cE^{\rm cr}(\x)^\dagger$. Since $\cE(\x)$ is hermitian, $\tilde\cE(\Omega,\vec x)^\dagger=\tilde\cE(-\Omega,\vec x)$. This implies $\tilde\cE^{\rm cr\dagger}(\Omega,\vec x)=\tilde\cE^{\rm cr}(-\Omega,\vec x)^\dagger$, which is supported at $\Omega<0$ only. These expressions have the same structure as the $\omega$-deformed flow operators of \cite{Korchemsky:2021okt}, see Eqs.~(3.7)--(3.11) therein; the elastic part shifts the frequency of a particle aligned with $q^\mu(\vec x)$ by $\Omega$, while pairs are created for $\Omega>0$ and annihilated for $\Omega<0$. 

The action of the energy operator is simpler in frequency space. In particular, on a single massless particle $|k\rangle$ with $k^\mu=\omega_k\, q^\mu(\vec x_k)$, the elastic energy operator acts as
\begin{equation}
\label{eq:elastic-action}
\tilde\cE^{\rm el}(\Omega,\vec x)\, |k\rangle = (2\pi)^3\,\delta^{(2)}(\vec x-\vec x_k)\, \Theta(\omega_k+\Omega)\,  (\omega_k+\Omega)\,  |(\omega_k+\Omega)\, q(\vec x_k)\rangle\,,
\end{equation}
i.e., it shifts by $\Omega$ the frequency of the particle whenever its direction is aligned with $\vec x$, and preserves its helicity. On the other hand, the operator $\tilde\cE^{\rm cr}$ creates a pair of massless particles of opposite helicities of any massless species, both directed along $q^\mu(\vec x)$.

\paragraph{Constraint from translation covariance.} Following \eqref{eq:translation}, we have
\begin{equation}
U(a)^\dagger\, \cE(u,\vec x)\, U(a)=\cE\big(u-a\cdot q(\vec x),\vec x\big)\,,
\end{equation}
where $U(a)=e^{i\, a \cdot P}$ is the unitary operator implementing the spacetime translations $X^\mu\to X^\mu+a^\mu$. Consequently, every matrix element between momentum eigenstates of the form
\begin{equation}
\langle {\rm bra}| \tilde\cE(\Omega,\vec x)|{\rm ket} \rangle\,,
\end{equation}
is supported on
\begin{equation}
\label{eq:mismatch}
P^\mu_{\rm bra}-P^\mu_{\rm ket} = \Omega\, q^\mu(\vec x)\,.
\end{equation}

\paragraph{Zero-frequency limit.} At $\Omega=0$, the creation terms drop out, as the range of integration in \eqref{E cr Omega} vanishes. What remains is the energy flux in the direction $\vec x$, integrated over retarded time,
\begin{equation}
\label{eq:lightray}
\tilde\cE(0,\vec x)= \int_{-\infty}^\infty du\; \cE(u,\vec x)=\frac{1}{16\pi^3}\, \tilde\cE^{\rm el}(0,\vec x)\,,
\end{equation}
whose action on multi-particle states is simply
\begin{equation}
\tilde\cE(0,\vec x)\,|k_1\ldots k_n\rangle = \frac12 \sum_{a=1}^n \omega_a\, \delta^{(2)}(\vec x-\vec x_a)\, |k_1\ldots k_n\rangle\,,
\end{equation}
i.e., it records the sum of frequencies of massless particles aligned with $q^\mu(\vec x)$. This is the standard light-ray operator written in flat Bondi coordinates.

\section{Reading of the energy detector}
\label{sec: one-point}

We now turn to the expectation value of the local energy operator $\cE(\x)$ in a state $|\psi\rangle$ prepared in the asymptotic past,
\begin{equation}
\langle \psi| \cE(\x) |\psi \rangle\,,
\end{equation}
which we refer to as the \emph{detector reading}. We will study its general structure using the formalism of Kosower--Maybee--O'Connell (KMOC) \cite{Kosower:2018adc,Kosower:2022yvp}, introduced for the impulse and the radiated momentum, and extended to the waveform in \cite{Cristofoli:2021vyo}. In Section~\ref{sec:general}, we express the detector reading in terms of two-point functions of creation and annihilation operators in the scattered state, and show that its elastic part is manifestly positive while its pair-emission part integrates to zero over retarded time. In Section~\ref{sec:two-particle}, we specialize to a massive two-particle wavepacket state and write these two-point functions in terms of scattering amplitudes. Finally, in Section~\ref{sec:classical}, we decompose the detector reading into the energy flux of the mean radiation field and a contribution from its quantum fluctuations, and discuss the conditions under which the latter is suppressed in the classical limit.

\subsection{General structure}
\label{sec:general}
The local energy operator $\cE(\x)$ has been defined at future null infinity, and is therefore naturally expressed in terms of the creation and annihilation operators on the Fock space of outgoing particles. These are related to those of incoming particles by the S-matrix through
\begin{equation}
a_{\rm out}=S^\dagger a_{\rm in} S\,, 
\end{equation}
such that
\begin{equation}
\label{E in out}
\cE(\x)\equiv \cE_{\rm out}(\x) =S^\dagger\,\cE_{\rm in}(\x)\,S\,,
\end{equation}
where $\cE_{\rm in}(\x)$ is given by the same formulae \eqref{E split}--\eqref{E creation} upon the substitution $a \mapsto a_{\rm in}$. The detector reading is then
\begin{equation}
\label{E expectation}
\langle\psi|\cE(\x)|\psi\rangle=\langle\psi|S^\dagger\cE_{\rm in}(\x)S|\psi\rangle\,,
\end{equation}
i.e., the free detector $\cE_{\rm in}(\x)$ measured in the scattered state $S|\psi\rangle$.
Since $\cE_{\rm in}(\x)$ is quadratic in creation and annihilation operators $a^\dagger \equiv a_{\rm in}^\dagger$ and $a \equiv a_{\rm in}$, dropping the `in' labels from now on, its expectation value is entirely determined by the two-point functions of these operators in $S|\psi\rangle$. Setting $k_{1,2}=\omega_{1,2}\,q(\vec x)$, we define
\begin{equation}
\label{NM}
\begin{split}
N_\eta(\omega_1,\omega_2;\vec x)&\equiv\langle\psi|S^\dagger a^\dagger_\eta(k_1)\,a_\eta(k_2) S|\psi\rangle\,,\\
M_\eta(\omega_1,\omega_2;\vec x)&\equiv\langle\psi|S^\dagger a_\eta(k_1)\,a_{-\eta}(k_2) S|\psi\rangle\,,
\end{split}
\end{equation}
in terms of which \eqref{E split}--\eqref{E creation} yield
\begin{equation}
\label{E NM}
\begin{split}
\langle\psi|\cE(\x)|\psi\rangle&=\frac{1}{32\pi^4}\sum_\eta\int_0^\infty d\omega_1\,\omega_1\int_0^\infty d\omega_2\,\omega_2\, e^{i(\omega_1-\omega_2)u}\,N_\eta(\omega_1,\omega_2)\\
&+\frac{1}{32\pi^4}\sum_\eta {\rm Re}\left[ \int_0^\infty d\omega_1\,\omega_1\int_0^\infty d\omega_2\,\omega_2\, e^{-i(\omega_1+\omega_2)u}\,M_\eta(\omega_1,\omega_2)\right]\,.
\end{split}
\end{equation}
The first term comes from the elastic part of the detector, and the second from the creation and annihilation parts. The quantities \eqref{NM} can be further expanded by writing $S=1+i T$. Assuming that the in-state is composed of \textit{massive} particles only, so that $a_\eta(k)|\psi\rangle=0$, we obtain
\begin{align}
\label{N amplitude}
N_\eta(\omega_1,\omega_2;\vec x)&=\langle\psi|T^\dagger a^\dagger_\eta(k_1)a_\eta(k_2)T|\psi\rangle\,,\\
\label{M amplitude}
M_\eta(\omega_1,\omega_2;\vec x)&=i\,\langle\psi|a_\eta(k_1)a_{-\eta}(k_2)T|\psi\rangle+\langle\psi|T^\dagger a_\eta(k_1)a_{-\eta}(k_2)T|\psi\rangle\,.
\end{align}

Let us already note that the two contributions in \eqref{E NM} have rather different properties. The elastic part of the detector is manifestly positive semi-definite, since
\begin{equation}
\label{elastic positive}
\langle\psi|\cE^{\rm el}(\x)|\psi\rangle=\sum_\eta\Big\|\int_0^\infty d\omega\,\omega\,e^{-i\omega u}\,a_\eta(\omega q)\,S|\psi\rangle\Big\|^2\geq 0\,,
\end{equation}
while the pair-emission contribution integrates to zero over retarded time, see \eqref{eq:lightray}. The latter is therefore negative over some range of retarded time unless it is identically zero everywhere. In particular, whenever the pair-emission contribution dominates, the detector reading $\langle\psi|\cE(\x)|\psi\rangle$ becomes negative over some range of retarded time. This is in line with the fact that local energy densities are not positive operators in quantum field theory \cite{Epstein:1965zza}. In contrast, the light-ray operator \eqref{eq:lightray} is positive semi-definite.

\paragraph{Elastic contribution.} The elastic matrix element is evaluated by inserting a resolution of the identity on the Fock space of incoming particles, between $a^\dagger_\eta(k_1)$ and $a_\eta(k_2)$. Writing $a_\eta^\dagger(k) |X\rangle=|k^\eta X\rangle$, we obtain
\begin{equation}
\label{N inclusive}
N_\eta(\omega_1,\omega_2;\vec x)=\sum_X\, \langle \psi|T^\dagger |k^\eta_1 X\rangle \langle X k_2^\eta|T|\psi\rangle=\sum_X\,\langle X k_1^\eta|T|\psi\rangle^*\,\langle X k_2^\eta|T|\psi\rangle\,.
\end{equation}
This is an inclusive quantity: the `cut' product of two amplitudes for the emission of a massless particle along $q^\mu(\vec x)$, with frequencies $\omega_1$ and $\omega_2$ respectively, summed over all unobserved final states $X$.

\paragraph{Pair-emission contributions.} The first term in \eqref{M amplitude} simply reads $i\,\langle \psi\,k_1^\eta k_2^{-\eta}|T|\psi\rangle$, which is the scattering amplitude for the emission of two collinear massless particles with opposite helicities. In contrast to \eqref{N inclusive}, this quantity is exclusive: there is no summation over unobserved particles.

For the second term of \eqref{M amplitude}, inserting a resolution of the identity instead yields the inclusive quantity
\begin{equation}
\label{M cut}
\langle\psi|T^\dagger a_\eta(k_1)\,a_{-\eta}(k_2)\,T|\psi\rangle=\sum_X\,\langle X|T|\psi\rangle^*\,\langle X\,k_1^\eta k_2^{-\eta}|T|\psi\rangle\,,
\end{equation}
which is the product of the amplitudes for the scattering into $X$, without and with the emission of the collinear pair, summed over $X$. It is the analogue of the cut contribution to the waveform described in \cite{Cristofoli:2021vyo}. 

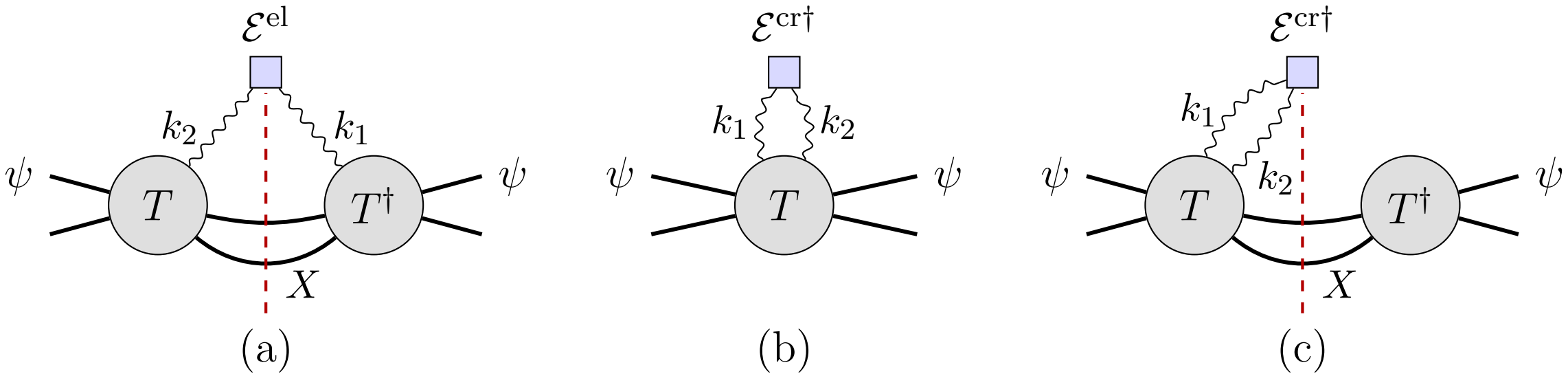
\begin{figure}[t]
\centering
\tikzset{
  massive/.style={line width=1.1pt},
  photon/.style={decorate,decoration={snake,amplitude=1.1pt,segment length=5pt,post length=1pt}},
  blob/.style={circle,draw,fill=gray!25,minimum size=0.95cm,inner sep=0pt},
  cut/.style={dashed,red!70!black,thick},
  det/.style={rectangle,draw,fill=blue!15,minimum size=0.3cm,inner sep=0pt},
}
\begin{tikzpicture}[scale=0.8]
  \node[blob] (L) at (-1.3,0) {$T$};
  \node[blob] (R) at (1.3,0) {$T^\dagger$};
  \draw[massive] (-2.6,0.35) node[left] {$\psi$} -- (L);
  \draw[massive] (-2.6,-0.35) -- (L);
  \draw[massive] (R) -- (2.6,0.35) node[right] {$\psi$};
  \draw[massive] (R) -- (2.6,-0.35);
  \draw[massive] (L) to[bend right=12] (R);
  \draw[massive] (L) to[bend right=40] (R);
  \node at (0.45,-0.95) {\small $X$};
  \node[det] (D) at (0,1.6) {};
  \draw[photon] (L) -- (D) node[midway,left=2pt] {\small $k_2$};
  \draw[photon] (R) -- (D) node[midway,right=2pt] {\small $k_1$};
  \node[above] at (D.north) {\small $\cE^{\rm el}$};
  \draw[cut] (0,-1.3) -- (0,1.35);
  \node at (0,-1.75) {(a)};
\end{tikzpicture}
\hspace{0.2cm}
\begin{tikzpicture}[scale=0.8]
  \node[blob] (B) at (0,0) {$T$};
  \draw[massive] (-1.6,0.35) node[left] {$\psi$} -- (B);
  \draw[massive] (-1.6,-0.35) -- (B);
  \draw[massive] (B) -- (1.6,0.35) node[right] {$\psi$};
  \draw[massive] (B) -- (1.6,-0.35);
  \node[det] (D) at (0,1.6) {};
  \draw[photon] (B) to[bend left=25] (D);
  \draw[photon] (B) to[bend right=25] (D);
  \node at (-0.65,1.0) {\small $k_1$};
  \node at (0.65,1.0) {\small $k_2$};
  \node[above] at (D.north) {\small $\cE^{\rm cr\dagger}$};
  \node at (0,-1.75) {(b)};
\end{tikzpicture}
\hspace{0.2cm}
\begin{tikzpicture}[scale=0.8]
  \node[blob] (L) at (-1.3,0) {$T$};
  \node[blob] (R) at (1.3,0) {$T^\dagger$};
  \draw[massive] (-2.6,0.35) node[left] {$\psi$} -- (L);
  \draw[massive] (-2.6,-0.35) -- (L);
  \draw[massive] (R) -- (2.6,0.35) node[right] {$\psi$};
  \draw[massive] (R) -- (2.6,-0.35);
  \draw[massive] (L) to[bend right=12] (R);
  \draw[massive] (L) to[bend right=40] (R);
  \node at (0.45,-0.95) {\small $X$};
  \node[det] (D) at (0,1.6) {};
  \draw[photon] (L) to[bend left=25] (D);
  \draw[photon] (L) to[bend right=10] (D);
  \node at (-1.25,1.15) {\small $k_1$};
  \node at (-0.32,0.33) {\small $k_2$};
  \node[above] at (D.north) {\small $\cE^{\rm cr\dagger}$};
  \draw[cut] (0,-1.3) -- (0,1.35);
  \node at (0,-1.75) {(c)};
\end{tikzpicture}
\caption{Contributions to the one-point energy detector reading for a massive in-state $|\psi\rangle$. Wavy lines are massless quanta collinear with $q^\mu(\vec x)$, absorbed by the detector operator. (a) Elastic contribution: two single-emission amplitudes glued along the unobserved final states $X$. (b) Exclusive pair emission. (c) Cut pair emission.}
\label{fig:contributions}
\end{figure}

The elastic, exclusive and cut pair-emission contributions are depicted in Figure~\ref{fig:contributions}.

\subsection{Two-particle in-state}
\label{sec:two-particle}

We now specialize to the two-particle wavepacket \eqref{eq:instate}, familiar from the KMOC formalism. For simplicity, we take the two massive particles to be distinct and stable, each carrying a separately conserved particle number, so that every final state $X$ contains the same two particles, plus arbitrarily many others. This is the case, for instance, for two distinct complex scalar fields minimally coupled to electromagnetism, as considered in Section~\ref{sec:sQED}. At leading order in perturbation theory, the unobserved states $X$ in \eqref{N inclusive} and \eqref{M cut} thus consist of the same two massive particles only, while the general case involves matrix elements of the form
\begin{equation}
\label{T on psi}
\begin{split}
\langle r_1\,r_2\, Y|T|\psi\rangle&=\int[d^3p_1]\,[d^3p_2]\;\phi_1(p_1)\,\phi_2(p_2)\;e^{-ib\cdot p_1/\hbar}\\
&\times
\mathcal{A}\big(p_1p_2\to r_1 r_2 Y\big)\,(2\pi)^4\,\delta^{(4)}\big(p_1+p_2-r_1-r_2-P_Y\big)\,,
\end{split}
\end{equation}
where $r_1$ and $r_2$ denote the final momenta of the two massive particles, and $Y$ denotes any additional set of massless or massive particles of total momentum $P_Y$.

Following \cite{Kosower:2018adc}, it is convenient to parametrize the momenta of the bra states $p_a'$ with respect to the momenta $p_a$ of the ket state, as $p'_a=p_a+\sigma_a$. The corresponding phase-space measure at fixed $p_a$ then reads
\begin{equation}
\label{sigma measure}
[d^3 p'_a]=\frac{d^4 p'_a}{(2\pi)^3}\, \delta_+(p_a'^2+m_a^2)=\frac{d^4 \sigma_a}{(2\pi)^3}\, \delta_+(2p_a\cdot \sigma_a+\sigma_a^2)\,,
\end{equation}
where the positive-energy delta function was defined in \eqref{delta+}.

\paragraph{Elastic contribution.} Inserting \eqref{T on psi} into \eqref{N inclusive}, we first get
\begin{equation}
\label{N two-particle}
\begin{split}
N_\eta(\omega_1,\omega_2;\vec x)&=(2\pi)^8 \sum_Y \int\prod_{a=1,2}[d^3r_a]\,[d^3 p_a]\,[d^3 p'_a]\;\phi_a(p_a)\,\phi_a(p_a')\;e^{ib\cdot(p_1'-p_1)/\hbar}\\
&\times\mathcal{A}\left(p_1'p_2' \to r_1 r_2\, k_1^\eta\, Y\right)^* \mathcal{A}\left(p_1p_2\to r_1 r_2\, k_2^\eta\, Y\right)\\
&\times\delta^{(4)}\left(p_1+p_2-r_1-r_2-k_2-P_Y\right)\delta^{(4)}\left(p_1'+p_2'-p_1-p_2-k_1+k_2\right)\,,
\end{split}
\end{equation}
where $\sum_Y$ includes the phase-space integrals over the additional particles and the corresponding symmetry factors.
Following KMOC methodology \cite{Kosower:2018adc}, we trade the integrals over the bra momenta for integrals over the momentum mismatches $\sigma_a=p_a'-p_a$, using \eqref{sigma measure}. The second delta function then sets $\sigma_1+\sigma_2=k_1-k_2$, and we use it to perform the $\sigma_2$ integral,
\begin{equation}
\label{N two-particle reduced}
\begin{split}
N_\eta(\omega_1,\omega_2;\vec x)&=\sum_Y \int\frac{d^4\sigma_1}{(2\pi)^2}\prod_{a=1,2}[d^3r_a]\,[d^3 p_a]\;\phi_a(p_a)\, \phi_a(p_a+\sigma_a)\, \delta_+(2p_a\cdot\sigma_a+\sigma_a^2)\, e^{ib\cdot\sigma_1/\hbar}\\
&\times\mathcal{A}\left(p_1+\sigma_1,\,p_2+\sigma_2 \to r_1 r_2\, k_1^\eta\, Y\right)^* \mathcal{A}\left(p_1p_2\to r_1 r_2\, k_2^\eta\, Y\right)\\
&\times(2\pi)^4\,\delta^{(4)}\left(p_1+p_2-r_1-r_2-k_2-P_Y\right)\,,
\end{split}
\end{equation}
with
\begin{equation}
\sigma_2=-\sigma_1+k_1-k_2\,.
\end{equation}
The momentum mismatch $k_1-k_2=(\omega_1-\omega_2)\,q(\vec x)$ is the one injected by the elastic part of the detector at frequency $\Omega=\omega_1-\omega_2$, see \eqref{eq:mismatch}.

\paragraph{Pair-emission contributions.} Similarly, the first term in \eqref{M amplitude} reads
\begin{equation}
\label{M excl two-particle}
\begin{split}
\langle \psi \, k_1^\eta k_2^{-\eta}|T|\psi\rangle&= (2\pi)^4\int\prod_{a=1,2}[d^3p_a]\, [d^3 p'_a]\;\phi_a(p_a)\,\phi_a(p_a')\;e^{ib\cdot (p_1'-p_1)/\hbar}\\
&\times\mathcal{A}\left(p_1p_2\to p_1'p_2'\, k_1^\eta k_2^{-\eta}\right)\delta^{(4)}\left(p_1+p_2-p_1'-p_2'-k_1-k_2\right)\,.
\end{split}
\end{equation}
Trading the integrals over $p_a'$ for integrals over $\sigma_a=p_a'-p_a$, the delta function sets $\sigma_2=-\sigma_1-k_1-k_2$, so that
\begin{equation}
\label{M excl reduced}
\begin{split}
\langle \psi \, k_1^\eta k_2^{-\eta}|T|\psi\rangle&= \int \frac{d^4\sigma_1}{(2\pi)^2}\prod_{a=1,2}[d^3p_a]\;\phi_a(p_a)\,\phi_a(p_a+\sigma_a)\,\delta_+(2p_a\cdot\sigma_a+\sigma_a^2)\,e^{ib\cdot \sigma_1/\hbar}\\
&\times\mathcal{A}\left(p_1p_2\to p_1+\sigma_1,\, p_2+\sigma_2,\, k_1^\eta k_2^{-\eta}\right)\,.
\end{split}
\end{equation}
In contrast to the elastic contribution, there is no sum over unobserved states: the final state consists of the two massive particles and the detected pair of massless particles, projected back onto the initial wavepackets.

For the second term in \eqref{M amplitude}, applying again the same steps yields
\begin{equation}
\label{M cut reduced}
\begin{split}
\langle\psi|&T^\dagger a_\eta(k_1)\,a_{-\eta}(k_2)\,T|\psi\rangle\\
&=\sum_Y \int\frac{d^4\sigma_1}{(2\pi)^2}\prod_{a=1,2}[d^3r_a][d^3 p_a]\,\phi_a(p_a)\, \phi_a(p_a+\sigma_a)\, \delta_+(2p_a\cdot\sigma_a+\sigma_a^2)\, e^{ib\cdot\sigma_1/\hbar}\\
&\times\mathcal{A}\left(p_1+\sigma_1,\,p_2+\sigma_2 \to r_1 r_2\, Y\right)^* \mathcal{A}\left(p_1p_2\to r_1 r_2\, k_1^\eta k_2^{-\eta}\, Y\right)\\
&\times(2\pi)^4\,\delta^{(4)}\left(p_1+p_2-r_1-r_2-k_1-k_2-P_Y\right)\,,
\end{split}
\end{equation}
again with $\sigma_2=-\sigma_1-k_1-k_2$.

In both pair-emission contributions, the momentum mismatch $k_1+k_2=(\omega_1+\omega_2)\,q(\vec x)$ is the one injected by the pair-annihilation part $\tilde\cE^{\rm cr\dagger}$ of the detector at frequency $\Omega=-(\omega_1+\omega_2)<0$, see \eqref{eq:mismatch}, in accordance with the phase $e^{-i(\omega_1+\omega_2)u}$ in \eqref{E NM}.

\subsection{Classical limit}
\label{sec:classical}

We now restore $\hbar$ and consider the classical limit of the detector reading, following \cite{Kosower:2018adc}. Momenta of massless particles, momentum mismatches and momentum transfers are written in terms of wavenumbers, e.g., $\bar k\equiv k/\hbar$ and $\bar\sigma\equiv\sigma/\hbar$, couplings are rescaled such that the classical charges are held fixed, e.g., $e=Q/\sqrt\hbar$ in electrodynamics with $Q$ fixed, and the wavepackets are subject to the hierarchy of scales \eqref{eq:goldilocks}. For concreteness, we use the terminology of electrodynamics whenever we refer to the coupling expansion, with $e$ the generic coupling of the massive particles to the radiation field. In this limit, the waveform amplitude, and therefore the expectation value of the radiation field at $\scri^+$, reduces to its classical counterpart \cite{Cristofoli:2021vyo}. The local energy detector differs from the radiation field in that it is quadratic in creation and annihilation operators. Its classical limit therefore does not automatically follow from that of the waveform: it also requires the two-point functions $N_\eta$ and $M_\eta$ to factorize into products of waveform amplitudes, i.e., the radiation to be emitted in a classical (coherent) state. 
As we shall see, the classical limit also restricts the detector resolution to time scales larger than the size of the wavepackets, a condition that is absent for time-integrated observables such as the radiated momentum \cite{Kosower:2018adc}.

We first separate the detector reading into the energy flux of the mean radiation field and a contribution from its quantum fluctuations. We then show that the latter is suppressed at leading order for the elastic contribution, and discuss the cancellations required for the pair-emission contribution.

\paragraph{Classical and connected parts.} Let us start by reviewing the classical treatment of the waveform amplitude \cite{Cristofoli:2021vyo},
\begin{equation}
\label{alpha definition}
\alpha_\eta(k)\equiv\langle\psi|S^\dagger a_\eta(k)\,S|\psi\rangle\,,
\end{equation}
defined so that the expectation value $\langle A^{(1)}_\mu(\x)\rangle$ of the radiation field at $\scri^+$ is given by \eqref{A (1)} upon replacing $a_\eta\mapsto\alpha_\eta$. For the two-particle state \eqref{eq:instate}, we have $a_\eta |\psi \rangle=0$, such that
\begin{equation}
\label{alpha}
\alpha_\eta(k)=i\,\langle\psi|S^\dagger a_\eta(k)\,T|\psi\rangle=i\sum_X\langle X|S|\psi\rangle^*\,\langle X\,k^\eta|T|\psi\rangle\,.
\end{equation}
The identity part of $S$ yields an exclusive contribution, while its $T$ part yields an inclusive cut contribution. The same steps leading to \eqref{M excl reduced} give the exclusive contribution
\begin{equation}
\label{alpha excl}
\begin{split}
\langle\psi\,k^\eta|T|\psi\rangle=\int \frac{d^4\sigma_1}{(2\pi)^2}\prod_{a=1,2}[d^3p_a]\, &\phi_a(p_a)\,\phi_a(p_a+\sigma_a)\,\delta_+(2p_a\cdot\sigma_a+\sigma_a^2)\,e^{ib\cdot \sigma_1/\hbar}\\
&\times \mathcal{A}\left(p_1p_2\to p_1+\sigma_1,\, p_2+\sigma_2,\, k^\eta\right)\,,
\end{split}
\end{equation}
with $\sigma_2=-\sigma_1-k$, while the cut contribution takes the same form as \eqref{M cut reduced}, with the pair $k_1^\eta k_2^{-\eta}$ replaced by the single massless particle $k^\eta$.
In the classical regime, the integrals over the momentum mismatches are dominated by $\sigma_a\sim\hbar/\sqrt{b^2}$, as a result of the phase $e^{ib\cdot\sigma_1/\hbar}$, while the wavefunctions vary on the much larger scale $\hbar/\ell_w$, so that $\phi_a(p_a+\sigma_a)\simeq\phi_a(p_a)$ under the integrals, up to corrections of relative order $\ell_w/\sqrt{b^2}$. Both contributions then reduce to averages over the wavepackets, which we generically denote by
\begin{equation}
\label{classical bracket}
\langle\!\langle f(p_1,p_2)\rangle\!\rangle\equiv\int\prod_{a=1,2}[d^3p_a]\,\phi_a(p_a)^2\,f(p_1,p_2)\,,
\end{equation}
following the standard KMOC notation \cite{Kosower:2018adc}.
This average localizes the momenta at their classical values $p_a=m_av_a$, up to corrections of relative order $\xi_a$. Upon rescaling $\sigma_a=\hbar\bar\sigma_a$ and $k=\hbar\bar k$, the waveform amplitude reduces to the Fourier transform of the classical current $\tilde J^\mu(\bar k)$ contracted with the polarization vector \cite{Cristofoli:2021vyo}.

The local energy detector considered here is quadratic in creation and annihilation operators, and its classical limit therefore involves more than the classical limit of the waveform. To show this, we separate the two-point functions \eqref{NM} into factorized and connected parts, i.e.,
\begin{equation}
\label{NM connected}
N_\eta=\alpha^*_\eta(k_1)\,\alpha_\eta(k_2)+N^{c}_\eta\,,\qquad M_\eta=\alpha_\eta(k_1)\,\alpha_{-\eta}(k_2)+M^{c}_\eta\,,
\end{equation}
where the connected parts are the two-point functions of the shifted operators $\delta a_\eta(k)\equiv a_\eta(k)-\alpha_\eta(k)$,
\begin{equation}
N^c_\eta=\langle\psi|S^\dagger\,\delta a^\dagger_\eta(k_1)\,\delta a_\eta(k_2)\,S|\psi\rangle\,,\qquad M^c_\eta=\langle\psi|S^\dagger\,\delta a_\eta(k_1)\,\delta a_{-\eta}(k_2)\,S|\psi\rangle\,.
\end{equation}
The connected part $M^c_\eta$ is the waveform variance considered in \cite{Biswas:2024ept}, here evaluated for collinear photons, while $N^c_\eta$ is its analogue with one creation operator.
Inserted in \eqref{E NM}, this yields the exact decomposition
\begin{equation}
\label{E mean fluct}
\langle\psi|\cE(\x)|\psi\rangle=\cE[\alpha](\x)+\langle\psi|S^\dagger\,\cE[\delta a](\x)\,S|\psi\rangle\,,
\end{equation}
where $\cE[\alpha](\x)$ is defined from the expressions \eqref{E split}--\eqref{E creation} upon replacing the particle operators by the corresponding waveform amplitudes, $a_\eta\mapsto\alpha_\eta$ and $a_\eta^\dagger\mapsto\alpha_\eta^*$. This term corresponds to the energy flux of the mean radiation field, which reads $\cE[\alpha]=\partial_u\langle A^{(1)}_\mu\rangle\,\partial_u\langle A^{(1)\mu}\rangle$ for the Maxwell field. Similarly, $\cE[\delta a](\x)$ is obtained by substituting $a_\eta\mapsto\delta a_\eta$ in \eqref{E split}--\eqref{E creation}, so that the second term of \eqref{E mean fluct} is the detector reading of the quantum fluctuations around the mean field, given by \eqref{E NM} with $N_\eta\mapsto N^c_\eta$ and $M_\eta\mapsto M^c_\eta$. Its elastic part is positive semi-definite, for the same reason as \eqref{elastic positive}. Moreover, the fluctuation term vanishes identically whenever $S|\psi\rangle$ factorizes into a state of the massive particles and a coherent state of radiation, since $\delta a_\eta(k)$ then annihilates it. The classical limit of the detector reading therefore amounts to showing that the connected parts $N^c_\eta$ and $M^c_\eta$ are suppressed, which we now discuss for the elastic and pair-emission contributions in turn.

\paragraph{Elastic contribution.} To take the classical limit, it is convenient to use the final unobserved massive momenta $r_a$ as reference momenta \cite{Kosower:2018adc}. We write the initial momenta of the ket and the bra states as $p_a=r_a+w_a$ and $p_a'=r_a+w_a'$, respectively, such that the phase-space measures at fixed $r_a$ are
\begin{equation}
\label{w measure}
[d^3 p_a]=\frac{d^4 w_a}{(2\pi)^3}\, \delta_+(2r_a\cdot w_a+w_a^2)\,, \qquad  [d^3 p'_a]=\frac{d^4 w'_a}{(2\pi)^3}\, \delta_+(2r_a\cdot w'_a+w_a'^2)\,.
\end{equation}
In terms of these variables, \eqref{N two-particle} reads
\begin{equation}
\label{N final reference}
\begin{split}
N_\eta(\omega_1,\omega_2;\vec x)&=\sum_Y \int\prod_{a=1,2}[d^3r_a]\,[d^3 p_a]\,[d^3 p_a']\,\phi_a(r_a+w_a)\,\phi_a(r_a+w_a')\,e^{-ib\cdot(w_1-w_1')/\hbar}\\
&\times \mathcal{A}\big(r_1+w_1,\,r_2+w_2\to r_1 r_2\, k_2^\eta\, Y\big)\,(2\pi)^4\,\delta^{(4)}\big(w_1+w_2-k_2-P_Y\big)\\
&\times \mathcal{A}\big(r_1+w_1',\,r_2+w_2'\to r_1 r_2\, k_1^\eta\, Y\big)^*\,(2\pi)^4\,\delta^{(4)}\big(w_1'+w_2'-k_1-P_Y\big)\,.
\end{split}
\end{equation}
Each amplitude now carries its own momentum-conserving delta function, and the two are coupled only through the wavefunctions. As for the waveform amplitude, the shifts of the wavefunctions can be neglected in the classical regime. Just as for the momentum mismatches $\sigma_a$ in \eqref{alpha excl}, part of the momentum transfers $w_a$ and $w_a'$ is fixed by the detected massless momenta $k_{1,2}$ rather than by the impact parameter, since $w_1+w_2=k_2+P_Y$ and $w_1'+w_2'=k_1+P_Y$. Neglecting the shifts of the wavefunctions therefore requires
\begin{equation}
\label{eq:resolution}
|k_{1,2}\cdot v_a|\,\ell_w\ll\hbar\,,\qquad a=1,2\,,
\end{equation}
i.e., the detector must not resolve retarded time scales comparable to the size of the wavepackets (as measured in their rest frames). This condition is satisfied where the classical radiation spectrum has its support, see Section~\ref{sec:sQED classical}, but restricts the range of frequencies over which the classical limit of the detector reading applies. Under these conditions, the $w_a$ and $w_a'$ integrals factorize, and we get
\begin{equation}
\label{N factorized}
N_\eta(\omega_1,\omega_2;\vec x)=\hbar^{-3}\sum_Y\big\langle\!\big\langle\mathcal R(k_1^\eta;Y)^*\,\mathcal R(k_2^\eta;Y)\big\rangle\!\big\rangle\left(1+O\big(\ell_w/\sqrt{b^2}\big)\right)\,,
\end{equation}
with the radiation kernel defined as
\begin{equation}
\label{radiation kernel}
\begin{split}
\mathcal R(k^\eta;Y)&\equiv\hbar^{3/2}\int\prod_{a=1,2}\frac{d^4 w_a}{(2\pi)^3}\,\delta_+(2r_a\cdot w_a+w_a^2)\;e^{-ib\cdot w_1/\hbar}\\
&\times\mathcal{A}\left(r_1+w_1,\,r_2+w_2\to r_1 r_2\, k^\eta\, Y\right)(2\pi)^4\,\delta^{(4)}(w_1+w_2-k-P_Y)\,.
\end{split}
\end{equation}
This coincides with the radiation kernel of \cite{Kosower:2018adc}, whose normalization is chosen such that it is of order $\hbar^0$ in the classical limit. In \eqref{N factorized} it is evaluated for two different massless momenta $k_{1,2}=\omega_{1,2}\, q(\vec x)$ pointing along the same direction.

At leading order in the coupling, $Y=\emptyset$ and the radiation kernel is given by tree-level five-point amplitudes. Rescaling $w_a=\hbar\bar w_a$ and $k=\hbar\bar k$, and dropping the terms that are subleading in $\hbar$ inside the on-shell delta functions, we may perform the $w_2$ integral, yielding
\begin{equation}
\label{kernel LO}
\begin{split}
\mathcal R^{(0)}(k^\eta)&=\hbar^{3/2}\int\frac{d^4w_1}{(2\pi)^2}\;\delta(2r_1\cdot w_1)\,\delta(2r_2\cdot w_2)\,e^{-ib\cdot w_1/\hbar}\\
&\times\mathcal{A}^{(0)}\left(r_1+w_1,\,r_2+k-w_1\to r_1,\,r_2,\,k^\eta\right)\,,
\end{split}
\end{equation}
with $w_2=k-w_1$, which coincides with the leading-order radiation kernel of \cite{Kosower:2018adc}, upon extracting the couplings from the amplitude. At this order, the waveform amplitude is given by the exclusive contribution \eqref{alpha excl} alone. Applying to it the same change of variables, $p_a=r_a+w_a$, and neglecting the shifts of the wavefunctions, one simply has
\begin{equation}
\label{alpha LO kernel}
\alpha_\eta(k)=i\,\hbar^{-3/2}\,\big\langle\!\big\langle\mathcal R^{(0)}(k^\eta)\big\rangle\!\big\rangle\,.
\end{equation}
The connected part of the elastic contribution is therefore the covariance of the radiation kernel over the wavepackets,
\begin{equation}
\label{N connected LO}
N^c_\eta(\omega_1,\omega_2;\vec x)\approx \hbar^{-3}\left[\big\langle\!\big\langle\mathcal R^{(0)}(k_1^\eta)^*\,\mathcal R^{(0)}(k_2^\eta)\big\rangle\!\big\rangle-\big\langle\!\big\langle\mathcal R^{(0)}(k_1^\eta)\big\rangle\!\big\rangle^*\big\langle\!\big\langle\mathcal R^{(0)}(k_2^\eta)\big\rangle\!\big\rangle\right]\,,
\end{equation}
up to corrections of relative order $\ell_w/\sqrt{b^2}$. 
To see that it is suppressed, let us expand the kernels around the mean final momenta $\bar r_a\equiv\langle\!\langle r_a\rangle\!\rangle=m_av_a+O(\xi_a)$. The constant and linear terms in $\delta r_a=r_a-\bar r_a$ cancel in the covariance, which is therefore quadratic in the fluctuations,
\begin{equation}
\label{N connected covariance}
N^c_\eta(\omega_1,\omega_2;\vec x)\approx \hbar^{-3}\,\langle\!\langle\delta r_a^\mu\,\delta r_b^\nu\rangle\!\rangle\;\frac{\partial\mathcal R^{(0)}(k_1^\eta)^*}{\partial r_a^\mu}\,\frac{\partial\mathcal R^{(0)}(k_2^\eta)}{\partial r_b^\nu}\bigg|_{r=\bar r}\,.
\end{equation}
In the classical limit, the kernel depends on $r_a$ only through the velocities $r_a/m_a$, so that its derivatives are of order $\mathcal R^{(0)}/m_a$, while $\langle\!\langle\delta r_a^\mu\,\delta r_a^\nu\rangle\!\rangle=O(\xi_a\,m_a^2)$ by \eqref{eq:spread}. Hence $N^c_\eta$ is suppressed by $\xi \ll 1$ with respect to $N_\eta$, and in the classical limit
\begin{equation}
\label{N LO classical}
N_\eta(\omega_1,\omega_2;\vec x)\approx \alpha_\eta(k_1)^*\,\alpha_\eta(k_2)=\hbar^{-3}\,\mathcal R^{(0)}(k_1^\eta)^*\,\mathcal R^{(0)}(k_2^\eta)\Big|_{r_a=m_av_a}\,.
\end{equation}
In other words, the elastic part of the fluctuation term in \eqref{E mean fluct} vanishes at leading order. Integrating \eqref{E NM} over $u$ sets $\omega_1=\omega_2$, and \eqref{N factorized} then reproduces the perfect-square form of the radiated momentum given in Eqs.~(4.39)--(4.41) of \cite{Kosower:2018adc}, consistently with \eqref{eq:Kmu}.

Beyond leading order, the terms with $Y\neq\emptyset$ in \eqref{N factorized} do not factorize into products of waveform amplitudes by themselves, since the latter also receive contributions from the cut term in \eqref{alpha}, as for the pair-emission contribution discussed next.

\paragraph{Pair-emission contributions.} Since $a_\eta(k)|\psi\rangle=0$, the two terms in \eqref{M amplitude} combine into
\begin{equation}
\label{M S T}
M_\eta(\omega_1,\omega_2;\vec x)=i\,\langle\psi|S^\dagger a_\eta(k_1)\,a_{-\eta}(k_2)\,T|\psi\rangle=i\sum_X\,\langle X|S|\psi\rangle^*\,\langle X\,k_1^\eta k_2^{-\eta}|T|\psi\rangle\,,
\end{equation}
which has the same structure as the waveform amplitude \eqref{alpha}. The exclusive contribution \eqref{M excl reduced} arises from the identity part of $S$, and the cut contribution \eqref{M cut reduced} from its $T$ part. As for the elastic contribution, we use the final massive momenta $r_a$ as reference momenta, and generalize the radiation kernel \eqref{radiation kernel} to an arbitrary set $\mathcal K$ of $|\mathcal K|$ detected massless particles of total momentum $P_{\mathcal K}$,
\begin{equation}
\label{radiation kernel general}
\begin{split}
\mathcal R(\mathcal K;Y)&\equiv\hbar^{3|\mathcal K|/2}\int\prod_{a=1,2}\frac{d^4 w_a}{(2\pi)^3}\,\delta_+(2r_a\cdot w_a+w_a^2)\;e^{-ib\cdot w_1/\hbar}\\
&\times\mathcal{A}\left(r_1+w_1,\,r_2+w_2\to r_1 r_2\, \mathcal K\, Y\right)(2\pi)^4\,\delta^{(4)}(w_1+w_2-P_{\mathcal K}-P_Y)\,,
\end{split}
\end{equation}
which reduces to \eqref{radiation kernel} for $\mathcal K=\{k^\eta\}$. We also define the S-matrix kernel
\begin{equation}
\label{S kernel}
\mathcal S(Y)\equiv\delta_{Y,\emptyset}+i\,\mathcal R(\emptyset;Y)\,,
\end{equation}
where $\delta_{Y,\emptyset}$ stands for the identity contribution. Neglecting the shifts of the wavefunctions, which now requires \eqref{eq:resolution} with $k_{1,2}$ replaced by the total momentum $k_1+k_2=(\omega_1+\omega_2)\,q(\vec x)$ of the detected pair, we obtain
\begin{equation}
\label{M classical}
M_\eta(\omega_1,\omega_2;\vec x)=i\,\hbar^{-3}\sum_Y\big\langle\!\big\langle\mathcal S(Y)^*\,\mathcal R\big(k_1^\eta,k_2^{-\eta};Y\big)\big\rangle\!\big\rangle\left(1+O\big(\ell_w/\sqrt{b^2}\big)\right)\,.
\end{equation}
The same steps applied to \eqref{alpha} give the waveform amplitude to all orders,
\begin{equation}
\label{alpha classical}
\alpha_\eta(k)=i\,\hbar^{-3/2}\sum_Y\big\langle\!\big\langle\mathcal S(Y)^*\,\mathcal R\big(k^\eta;Y\big)\big\rangle\!\big\rangle\left(1+O\big(\ell_w/\sqrt{b^2}\big)\right)\,,
\end{equation}
which reduces to \eqref{alpha LO kernel} at leading order.

In contrast to the elastic contribution, the factorization of $M_\eta$ into a product of waveform amplitudes is not manifest even at lowest order, where $M_\eta$ involves a single amplitude with two emitted massless particles, while $\alpha_\eta(k_1)\,\alpha_{-\eta}(k_2)$ involves the product of two amplitudes with one emitted particle each. At lowest order in the coupling, only $Y=\emptyset$ and the identity part of $\mathcal S$ contribute, and \eqref{M classical} reduces to the exclusive contribution given by the tree-level six-point amplitude. Since the product of waveform amplitudes starts at next-to-leading order in the coupling, this contribution is entirely connected and must be suppressed in the classical limit. Indeed, with $e=Q/\sqrt\hbar$, $\sigma_a=\hbar\bar\sigma_a$ and $k_{1,2}=\hbar\bar k_{1,2}$, the normalization of \eqref{radiation kernel general} is such that each tree-level kernel $\mathcal R(\mathcal K;\emptyset)$ is of order $e^{2+|\mathcal K|}\hbar^{3|\mathcal K|/2}$ times a function of the wavenumbers. Since $\mathcal R(k_1^\eta,k_2^{-\eta};\emptyset)$ and $\mathcal R(k_1^\eta;\emptyset)\,\mathcal R(k_2^{-\eta};\emptyset)$ carry the same power of $\hbar$, the exclusive six-point contribution is of relative order $e^4/e^6=\hbar/Q^2$ with respect to $\alpha_\eta(k_1)\,\alpha_{-\eta}(k_2)$.

At $O(e^6)$, still only $Y=\emptyset$ contributes, since an additional massless particle in $Y$ costs at least two further powers of the coupling in $\mathcal S(Y)^*\,\mathcal R(k_1^\eta,k_2^{-\eta};Y)$. The two contributions are the one-loop six-point amplitude in the exclusive part, and the product of the tree-level four-point and six-point kernels in the cut part. The four-point kernel $\mathcal R^{(0)}(\emptyset;\emptyset)$ is the Fourier transform of the tree-level amplitude to impact-parameter space, i.e., the leading eikonal phase, which is superclassical. Its product with the six-point kernel is therefore of the same order as $\alpha_\eta(k_1)\,\alpha_{-\eta}(k_2)$, but does not factorize. It is expected to cancel against the corresponding iteration of the eikonal phase in the one-loop six-point amplitude, as for the impulse at next-to-leading order \cite{Kosower:2018adc}, leaving $\alpha^{(3)}_\eta(k_1)\,\alpha^{(3)}_{-\eta}(k_2)$. We will assume that this is the case, and leave the proof to future work. The causal formulation of \cite{Biswas:2024ept}, in which the classical part of the waveform variance is shown to vanish at tree level, provides a natural framework for establishing it.

\section{Two-particle scattering in scalar QED}
\label{sec:sQED}

We now illustrate the general discussion of Section~\ref{sec: one-point} in the simplest setting: the scattering of two charged particles of charges $e_1,e_2$ and masses $m_1,m_2$ in scalar QED, prepared in the wavepacket state \eqref{eq:instate}. The classical energy flux arises at $O(e^6)$, which we evaluate in Section~\ref{sec:sQED classical}. The detector reading however starts at $O(e^4)$, where it is entirely given by the exclusive pair emission. We characterize this tree-level contribution in Section~\ref{sec:sQED pair}. It is quantum in nature, and dominates the time-resolved reading at weak coupling.  

As in Section~\ref{sec:classical}, we assume that the wavepackets are sharply peaked, and keep the leading term in the wavepacket spread: we replace $\phi_a(p_a)\,\phi_a(p_a+\sigma_a)\to\phi_a(p_a)^2$ and localize the ket momenta at $p_a=m_av_a$, while keeping the full dependence on the momentum mismatches and transfers. 
The resulting expressions below hold at finite $\hbar$, and are used as such in Section~\ref{sec:sQED pair}. In Section~\ref{sec:sQED classical}, we further take the classical limit of Section~\ref{sec:classical}, $\hbar\to0$ at fixed classical charges and wavenumbers, in which the reading reduces to the energy flux of the classical radiation field.

In this approximation, the integrals over the bra momenta take a simple form. Denoting the two-body phase space of massive particles with total momentum $P$ by
\begin{equation}
\label{Phi2}
d\Phi_2(p_1p_2;P)\equiv[d^3p_1]\,[d^3p_2]\,(2\pi)^4\,\delta^{(4)}(P-p_1-p_2)\,,
\end{equation}
the integrals over the mismatches $\sigma_a$ in \eqref{N two-particle reduced}, \eqref{M excl reduced} and \eqref{M cut reduced} combine with the on-shell conditions into a two-body phase space for the bra momenta $p_a'=p_a+\sigma_a$,
\begin{equation}
\label{sigma Phi2}
\int\frac{d^4\sigma_1}{(2\pi)^2}\;\delta_+\big(2p_1\cdot\sigma_1+\sigma_1^2\big)\,\delta_+\big(2p_2\cdot\sigma_2+\sigma_2^2\big)=\int d\Phi_2\big(p_1'p_2';P'\big)\,,
\end{equation}
where $\sigma_2=P'-p_1-p_2-\sigma_1$, and the total bra momentum $P'=p_1'+p_2'$ is fixed by the momentum mismatch injected by the detector. The integrals over the unobserved massive momenta $r_a$ similarly combine into two-body phase spaces. Since $b\cdot v_1=b\cdot v_2=0$, the phase only depends on the projection $\sigma_\perp$ of $\sigma_1$ onto the plane orthogonal to $v_1$ and $v_2$, $e^{ib\cdot\sigma_1/\hbar}=e^{ib\cdot\sigma_\perp/\hbar}$, so that the integral over the bra momenta is a two-dimensional Fourier transform to impact-parameter space, as is familiar from the KMOC formalism \cite{Kosower:2018adc,Cristofoli:2021vyo}. 

Using this representation with $p_a=m_av_a$, the three contributions of Section~\ref{sec:two-particle} take the following forms at their respective leading orders, where $\mathcal A_n$ denotes the tree-level $n$-point amplitude of scalar QED, with outgoing photons carrying the polarization vectors $\varepsilon^{(\eta)}(\vec x)^*$.
\begin{itemize}
\item \emph{Exclusive pair emission at $O(e^4)$.}
\begin{equation}
\label{Mexcl LO sQED}
\langle\psi\,k_1^\eta k_2^{-\eta}|T|\psi\rangle^{(4)}=\int d\Phi_2\big(p_1'p_2';P'\big)\,e^{ib\cdot\sigma_\perp/\hbar}\,\mathcal A_6\big(p_1p_2\to p_1'p_2'\,k_1^\eta k_2^{-\eta}\big)\,,
\end{equation}
with $P'=p_1+p_2-k_1-k_2$.
\item \emph{Cut pair emission at $O(e^6)$.} Only $Y=\emptyset$ contributes, since any additional photon in $Y$ costs two further powers of the coupling, and
\begin{equation}
\label{Mcut LO sQED}
\begin{split}
\langle\psi|T^\dagger a_\eta(k_1)a_{-\eta}(k_2)T|\psi\rangle^{(6)}&=\int d\Phi_2\big(p_1'p_2';P'\big)\, e^{ib\cdot\sigma_\perp/\hbar} \int d\Phi_2\big(r_1r_2;P'\big)\\
&\times
\mathcal A_4\big(p_1'p_2'\to r_1r_2\big)^* \mathcal A_6\big(p_1p_2\to r_1r_2\,k_1^\eta k_2^{-\eta}\big)\,,
\end{split}
\end{equation}
with $P'=p_1+p_2-k_1-k_2$.
\item \emph{Elastic contribution at $O(e^6)$.} Again only $Y=\emptyset$ contributes, and
\begin{equation}
\label{N LO sQED}
\begin{split}
N^{(6)}_\eta(\omega_1,\omega_2;\vec x)&=\int d\Phi_2\big(p_1'p_2';P'\big)\,e^{ib\cdot\sigma_\perp/\hbar}\int d\Phi_2\big(r_1r_2;\,p_1+p_2-k_2\big)\\
&\times  \mathcal A_5\big(p_1'p_2'\to r_1r_2\,k_1^\eta\big)^*\,\mathcal A_5\big(p_1p_2\to r_1r_2\,k_2^\eta\big)\,,
\end{split}
\end{equation}
with $P'=p_1+p_2+k_1-k_2$.
\end{itemize}
In the last two cases, the inner integral is a unitarity cut over the unobserved massive final state, without $b$-dependence, while the outer one is the Fourier transform to impact-parameter space. In all three cases, the remaining integrals thus reduce to compact two-body phase-space integrals. At $O(e^6)$, the pair emission also receives an exclusive contribution from the one-loop six-point amplitude, which is not captured by these tree-level expressions.

The exclusive pair emission \eqref{Mexcl LO sQED} will be explicitly discussed in Section~\ref{sec:sQED pair}. In Section~\ref{sec:sQED classical}, rather than evaluating each elastic and pair-emission contribution at $O(e^6)$ explicitly, we take a shortcut and directly compute the classical reading, which we decompose into elastic and pair-emission parts only afterwards.

\subsection{Classical reading at \texorpdfstring{$O(e^6)$}{O(e6)}}
\label{sec:sQED classical}

At $O(e^6)$, the elastic contribution factorizes in the classical limit as $N_\eta\to\alpha_\eta(k_1)^*\alpha_\eta(k_2)$, see \eqref{N LO classical}, where the leading-order waveform amplitude $\alpha_\eta$ is given by the tree-level five-point amplitude. For the pair-emission contribution, we assume that the non-factorizing terms identified in Section~\ref{sec:classical} cancel between the exclusive and cut contributions, such that $M_\eta\to\alpha_\eta(k_1)\,\alpha_{-\eta}(k_2)$. The detector reading then reduces to the energy flux of the mean radiation field, $\langle\cE(\x)\rangle=\cE[\alpha](\x)$, see \eqref{E mean fluct}, and is entirely determined by the waveform. The latter was computed at leading order from scattering amplitudes in \cite{Cristofoli:2021vyo}, by evaluating the five-point radiation kernel \eqref{kernel LO} in the classical limit. There, the kernel reduces to the Fourier transform of the classical current of two point charges moving along their perturbed trajectories, to first order in the coupling, such that $\langle A^{(1)}_\mu\rangle$ is the asymptotic Liénard--Wiechert field sourced by these charges. Rather than transforming the frequency-domain result of \cite{Cristofoli:2021vyo} back to retarded time, here we evaluate this classical field directly in the time domain, from the perturbed trajectories derived below. As we show at the end of this section, the resulting waveform consistently reproduces the frequency-domain result of \cite{Cristofoli:2021vyo}.

In Lorenz gauge and cartesian coordinates $X^\mu$, the retarded solution to Maxwell's equations $\square A_\mu=-J_\mu$ reads \cite{Jackson:1998nia}
\begin{equation}
A^\mu(X)=\frac{1}{2\pi}\int d^4X'\,\Theta(X^0-X'^0)\,\delta\left((X-X')^2\right) J^\mu(X')\,.
\end{equation}
The current associated with a point particle of charge $e$ following a trajectory $X^\mu(s)$ is simply
\begin{equation}
J^\mu(X)=e \int ds\, \delta^{(4)}(X-X(s))\,\dot X^\mu(s)\,, \qquad \dot X^\mu(s)\equiv  \frac{dX^\mu(s)}{ds}\,,
\end{equation}
such that
\begin{equation}
\label{Lienard}
\begin{split}
A^\mu(X)&=\frac{e}{2\pi}\int ds\,\Theta(X^0-X^0(s))\,\delta\big((X-X(s))^2\big)\, \dot X^\mu(s)\\
&=\frac{e}{4\pi} \frac{\dot X^\mu(s)}{\dot X(s) \cdot (X(s)-X)}\bigg|_{s=s_*(X)}\,,
\end{split}
\end{equation}
where $s_*(X)$ is the value of the proper time such that $X(s_*)$ lies on the past light cone of the evaluation point $X$, i.e.,
\begin{equation}
\label{lightcone condition}
(X-X(s_*))^2=0\,, \qquad X^0 > X^0(s_*)\,.
\end{equation}
The Liénard--Wiechert potential \eqref{Lienard} is the exact field produced by a moving point charge. We now apply it to the two scattered particles, the total field being the sum of their individual fields.

\paragraph{Perturbed trajectories.} To leading order, the two particles follow the straight trajectories \eqref{eq:trajectories} without interacting. At first order in perturbation theory, each particle is subject to the Lorentz force sourced by the boosted Coulomb field of the other particle, resulting in a modification of their trajectories, which we may therefore parametrize as
\begin{equation}
\label{perturbed trajectories}
X_1^\mu(s)=b^\mu+v_1^\mu\, s+Y_1^\mu(s)+O(e^4)\,, \qquad  X_2^\mu(s)=v_2^\mu\, s+Y_2^\mu(s)+O(e^4)\,.
\end{equation}
The $O(e^2)$ corrections $Y_a^\mu(s)$ to the leading trajectories \eqref{eq:trajectories} can actually be determined in closed form \cite{Compere:2025tzr}. Indeed, defining the relative Lorentz factor $\gamma\equiv-v_1\cdot v_2>1$ and the relative velocity $\beta\equiv\sqrt{1-\gamma^{-2}}$, the equations of motion determine the accelerations to be
\begin{equation}
\label{LO accelerations}
\begin{split}
\ddot Y_1^\mu(s)&=\frac{e_1e_2}{4\pi m_1}\,\frac{\gamma\, b^\mu+s\,(\gamma v_1-v_2)^\mu}{\big(b^2+\gamma^2 \beta^2 s^2\big)^{3/2}}\,,\\
\ddot Y_2^\mu(s)&=\frac{e_1e_2}{4\pi m_2}\,\frac{-\gamma\, b^\mu+s\,(\gamma v_2-v_1)^\mu}{\big(b^2+\gamma^2 \beta^2 s^2\big)^{3/2}}\,,
\end{split}
\end{equation}
where we have made use of $v_a^2=-1$ and $v_a \cdot b=0$ following the conventions given in \eqref{eq:trajectories}. Imposing that $\dot Y_a\to0$ as $s\to-\infty$, so that $v_a$ are the incoming velocities defining the wavepacket state \eqref{eq:instate}, \eqref{LO accelerations} integrate to\footnote{Note that $\dot Y_a \cdot v_a=0$ such that $(\dot X_a)^2=-1+O(e^4)$. Hence $s$ is still the proper time to first order in perturbation theory.}
\begin{equation}
\label{LO velocities}
\begin{split}
\dot Y_1^\mu(s)&=\frac{e_1e_2}{4\pi m_1 \beta \sqrt{b^2}}\Big[G_1(\tau)\, \hat b^\mu-(\gamma\beta)^{-1} \,G_0(\tau)\, (v_1-v_2/\gamma)^\mu\Big]\,,\\
\dot Y_2^\mu(s)&=\frac{e_1e_2}{4\pi m_2 \beta \sqrt{b^2}}\Big[-G_1(\tau)\, \hat b^\mu-(\gamma\beta)^{-1} \,G_0(\tau)\, (v_2-v_1/\gamma)^\mu\Big]\,,
\end{split}
\end{equation}
where we defined the unit spatial vector $\hat b^\mu\equiv b^\mu/\sqrt{b^2}$, the rescaled proper time $\tau\equiv \gamma \beta s/\sqrt{b^2}$, and the two dimensionless functions
\begin{equation}
\label{velocity profiles}
G_0(\tau)\equiv \frac{1}{\sqrt{1+\tau^2}}\,,\qquad G_1(\tau)\equiv 1+\frac{\tau}{\sqrt{1+\tau^2}}\,.
\end{equation}
Since $G_0$ vanishes at both ends of the real line while $G_1$ interpolates between $0$ and $2$, the particles acquire the net impulses
\begin{equation}
\label{Delta p}
\Delta p_1^\mu=-\Delta p_2^\mu= \lim_{s \to \infty} m_1\, \dot Y_1^\mu(s)= \frac{e_1e_2}{2\pi \beta} \frac{b^\mu}{b^2}\,,
\end{equation}
in agreement with the standard result obtained from explicit amplitude computation \cite{Kosower:2018adc}. At early and late times, however, $G_0(\tau)\sim1/|\tau|$, so that the velocities only approach their asymptotic values as $|s|^{-1}$. Consequently, the corrections $Y_a^\mu(s)$ contain logarithmic terms $\propto\ln|s|$ at both early and late times, in addition to the linear growth $(\Delta p_a^\mu/m_a)\,s$ at late times. This effect is a consequence of the long-range Coulomb interaction, and it underlies the classical logarithmic soft photon theorem \cite{Sahoo:2018lxl,Compere:2025tzr}.

\paragraph{Asymptotic waveform.} Having determined the trajectories of the two scattered particles to order $O(e^2)$, we can now evaluate their Liénard--Wiechert fields \eqref{Lienard} and the corresponding asymptotic waveform $A^{(1)}_\mu(\x)$ as defined in \eqref{asymptotic expansion Amu}. First, we have to solve the past light-cone condition \eqref{lightcone condition}. This can be done order by order in perturbation theory, assuming an expansion of the form
\begin{equation}
s_{*}(X)=\bar s_{*}(X)+\delta s_{*}(X)+O(e^4)\,.
\end{equation}
The general result was obtained in \cite{Compere:2025tzr}, which in the present case yields
\begin{equation}
\label{s* solutions}
\begin{split}
\bar s_{*}(X)&=-v \cdot X-\sqrt{(v \cdot X)^2+(X-b)^2}\,,\\
\delta s_{*}(X)&=-\frac{(X-b)\cdot Y(\bar s_*(X))}{\bar s_*(X)+v \cdot X}\,,
\end{split}
\end{equation}
where $v^\mu$ is the initial velocity of the particle, $b^\mu$ its impact parameter (which vanishes for particle 2), and $Y^\mu(s)$ its leading trajectory correction. Given that we are interested in the asymptotic waveform $A^{(1)}_\mu(\x)$, we switch to flat Bondi coordinates \eqref{Bondi coordinates} and evaluate these expressions in the large-$r$ limit, thereby obtaining\footnote{These expressions differ from those of \cite{Compere:2025tzr}, because there the limit is taken towards \textit{past} null infinity.}
\begin{equation}
\label{s* solutions asymptotic}
\begin{split}
\bar s_{*}&=-\frac{u+ b \cdot q(\vec x)}{v \cdot q(\vec x)}+O(r^{-1})\equiv \bar s_0(\x)+O(r^{-1})\,,\\
\delta s_{*}&=-\frac{q(\vec x)\cdot Y\big(\bar s_0(\x)\big)}{v\cdot q(\vec x)}+O(r^{-1})\,.
\end{split}
\end{equation}
In particular, we observe that $s_*$ and $X^\mu(s_*)$ stay finite in the large-$r$ limit at fixed $u$, such that the asymptotic waveform corresponding to the Liénard--Wiechert field \eqref{Lienard} is simply given by
\begin{equation}
\label{Lienard waveform}
A^{(1)}_\mu(\x)=-\frac{e}{4\pi}\,\frac{\dot X_\mu(s_0(\x))}{q(\vec x)\cdot\dot X(s_0(\x))}\,,
\end{equation}
with
\begin{equation}
s_0(\x)\equiv \lim_{r \to \infty} s_*(X)=\bar s_0(\x)+O(e^2)\,.
\end{equation}
The waveform expression \eqref{Lienard waveform} is exact, as it only relies on the fact that $s_*(X)$ is finite in the large-$r$ limit. Note that the longitudinal part of the field is constant and represents the Coulomb contribution,
\begin{equation}
q \cdot A^{(1)}=-\frac{e}{4\pi}\,.
\end{equation}
Hence, the radiative part carried by the time derivative of the asymptotic waveform is purely transverse, $q \cdot \partial_u A^{(1)}=0$.
Expanded to order $O(e^3)$, \eqref{Lienard waveform} explicitly yields
\begin{equation}
\label{perturbative waveform}
A^{(1)}_\mu(\x)=-\frac{e}{4\pi}\left(\frac{v_\mu}{v\cdot q}+\frac{\dot Y_\mu(s)\, (v \cdot q)-v_\mu\, (\dot Y(s) \cdot q)}{(v \cdot q)^2}\Big|_{s=\bar s_0(\x)}\right)+O(e^5)\,,
\end{equation}
which does not involve $\delta s_*$ to this order. This expression gives the waveform emitted by a single charged particle following a trajectory of the type \eqref{perturbed trajectories}.

\paragraph{Electromagnetic memory.} One of the simplest observables is the electromagnetic memory defined as
\begin{equation}
\Delta A^{(1)}_\mu(\vec x)\equiv \lim_{u \to +\infty} A^{(1)}_\mu(\x) - \lim_{u \to -\infty} A^{(1)}_\mu(\x)\,.
\end{equation}
Since $v_a\cdot q<0$ in \eqref{s* solutions asymptotic}, the limits $u\to\pm\infty$ correspond to $\bar s_0\to\pm\infty$, which are easy to evaluate. Using $\dot Y_a^\mu(-\infty)=0$ and $\dot Y_a^\mu(+\infty)=\Delta p_a/m_a$ from \eqref{Delta p}, and summing over the two particles, we find
\begin{equation}
\label{memory}
\Delta A^{(1)}_\mu(\vec x) = -\sum_{a=1,2}\frac{e_a}{4\pi m_a}\, \frac{\Delta p_{a\mu}\, (v_a \cdot q)-v_{a\mu}\, (\Delta p_a \cdot q)}{(v_a \cdot q)^2}+O(e^5)\,.
\end{equation}
Writing $p_a=m_av_a$ and $p'_a=p_a+\Delta p_a$ for the initial and final momenta, \eqref{memory} can be recast as
\begin{equation}
\label{memory soft factor}
\begin{split}
\Delta A^{(1)}_\mu(\vec x) &=-\sum_{a=1,2}\frac{e_a}{4\pi}\left(\frac{p'_{a\mu}}{q\cdot p_a}-\frac{p_{a\mu}(q\cdot p'_a)}{(q\cdot p_a)^2}\right)+O(e^5)\\
&= -\sum_{a=1,2}\frac{e_a}{4\pi}\left(\frac{p'_{a\mu}}{q\cdot p'_a}-\frac{p_{a\mu}}{q\cdot p_a}\right)+O(e^5)\,.
\end{split}
\end{equation}
This is precisely the soft photon factor associated with this elastic scattering process. It is the classical counterpart of the statement that the zero-frequency limit of the waveform amplitude is controlled by the soft photon theorem \cite{Low:1958sn,Weinberg:1965nx}.

\paragraph{Radiation and energy flux.}
The radiation reaching $\scri^+$ is encoded in the retarded-time derivative of the waveform. Since $\partial_u\bar s_{0,a}=-1/(v_a\cdot q)$, differentiating \eqref{perturbative waveform} and summing over the two particles yields
\begin{equation}
\label{dA perturbative}
f^\mu(\x)\equiv \partial_u A^{(1)\mu}(\x)=\sum_{a=1,2}\frac{e_a}{4\pi}\,\mathcal P_a^\mu\big(\ddot Y_a(\bar s_{0,a})\big)+O(e^5)\,,
\end{equation}
where we define the linear maps
\begin{equation}
\mathcal P_a^\mu(V)\equiv\frac{V^\mu}{(q\cdot v_a)^2}-\frac{v_a^\mu\,(q\cdot V)}{(q\cdot v_a)^3}\,,
\end{equation}
which satisfy $\mathcal P_a(v_a)=0=q\cdot\mathcal P_a$. 
Written in terms of the rescaled proper times
\begin{equation}
\label{s0 particles}
\tau_a(\x)=\frac{\gamma \beta\,\bar s_{0,a}(\x)}{\sqrt{b^2}}\,, \qquad \bar s_{0,1}(\x)=-\frac{u+q\cdot b}{q\cdot v_1}\,,\qquad \bar s_{0,2}(\x)=-\frac{u}{q\cdot v_2}\,,
\end{equation}
the accelerations \eqref{LO accelerations} read
\begin{equation}
\label{LO accelerations profiles}
\begin{split}
\ddot Y_1^\mu(\bar s_{0,1})&=\frac{e_1e_2}{4\pi m_1\, b^2}\Big[\gamma\, g_1(\tau_1)\,\hat b^\mu+(\gamma\beta)^{-1}\, g_0(\tau_1)\,(\gamma v_1-v_2)^\mu\Big]\,,\\
\ddot Y_2^\mu(\bar s_{0,2})&=\frac{e_1e_2}{4\pi m_2\, b^2}\Big[-\gamma\, g_1(\tau_2)\,\hat b^\mu+(\gamma\beta)^{-1}\, g_0(\tau_2)\,(\gamma v_2-v_1)^\mu\Big]\,,
\end{split}
\end{equation}
with
\begin{equation}
\label{profiles}
g_0(\tau)=-\partial_\tau G_0(\tau)=\frac{\tau}{(1+\tau^2)^{3/2}}\,,\qquad g_1(\tau)=\partial_\tau G_1(\tau)=\frac{1}{(1+\tau^2)^{3/2}}\,.
\end{equation}
Inserting \eqref{LO accelerations profiles} into \eqref{dA perturbative}, we obtain
\begin{equation}
\label{LO waveform}
\begin{split}
f^\mu(\x)=\frac{e_1e_2}{16\pi^2 b^2}\bigg[&\frac{e_1}{m_1}\Big(\gamma\,g_1(\tau_1)\,\mathcal P^\mu_1(\hat b)-(\gamma \beta)^{-1}\,g_0(\tau_1)\,\mathcal P^\mu_1(v_2)\Big)\\
-\,&\frac{e_2}{m_2}\Big(\gamma\,g_1(\tau_2)\,\mathcal P^\mu_2(\hat b)+(\gamma \beta)^{-1}\,g_0(\tau_2)\,\mathcal P^\mu_2(v_1)\Big)\bigg]+O(e^5)\,.
\end{split}
\end{equation}
The dependence on the retarded time $u$ is entirely contained in the dimensionless functions \eqref{profiles}. The dependence on the sky direction $\vec x$ is carried by the polarization structures $\mathcal P_a(\hat b)$ and $\mathcal P_a(v_b)$ and by the rescaled proper times \eqref{s0 particles}. The profiles \eqref{profiles} are analytic, with branch points at $\tau=\pm i$, so that the spectrum of the radiation emitted by particle $a$ decays exponentially at frequencies $\omega\gg \gamma \beta/\big(\sqrt{b^2}\,(-q\cdot v_a)\big)$. Condition \eqref{eq:resolution} therefore only restricts the classical description of exponentially small contributions. The time-domain waveform \eqref{LO waveform} is found to agree with the frequency-domain result of \cite{Cristofoli:2021vyo}, as we explain in more detail at the end of this section. The derivation presented here is arguably more straightforward, as it is classical and performed directly in position space.

The classical detector reading is the energy flux of the waveform \eqref{LO waveform}, namely
\begin{equation}
\label{LO flux}
\cE[\alpha](\x)=f(\x)\cdot f(\x)+O(e^8)\,.
\end{equation}
Since $q\cdot f=0$, only the components of $f$ along the transverse frame \eqref{eq:frame} contribute. Indeed, inserting the completeness relation $\eta^{\mu\nu}=-q^\mu n^\nu-n^\mu q^\nu+\delta^{ij} \varepsilon_i^{\,\mu}\varepsilon_j^{\,\nu}$ gives
\begin{equation}
\label{LO flux transverse}
\cE[\alpha](\x)=\sum_{i=1,2} (\varepsilon_i \cdot f(\x))^2+O(e^8)\,,
\end{equation}
which makes manifest that the classical reading is the sum of the intensities of the two linear polarizations, and is therefore positive everywhere on $\scri^+$. At large $|u|$, the profiles decay as $g_1\sim|\tau|^{-3}$ and $g_0\sim \tau^{-2}\,{\rm sgn}\,\tau$, so that $f=O(u^{-2})$ and the classical reading decays as $u^{-4}$.


\begin{figure}[h!]
\centering
\includegraphics[width=\textwidth]{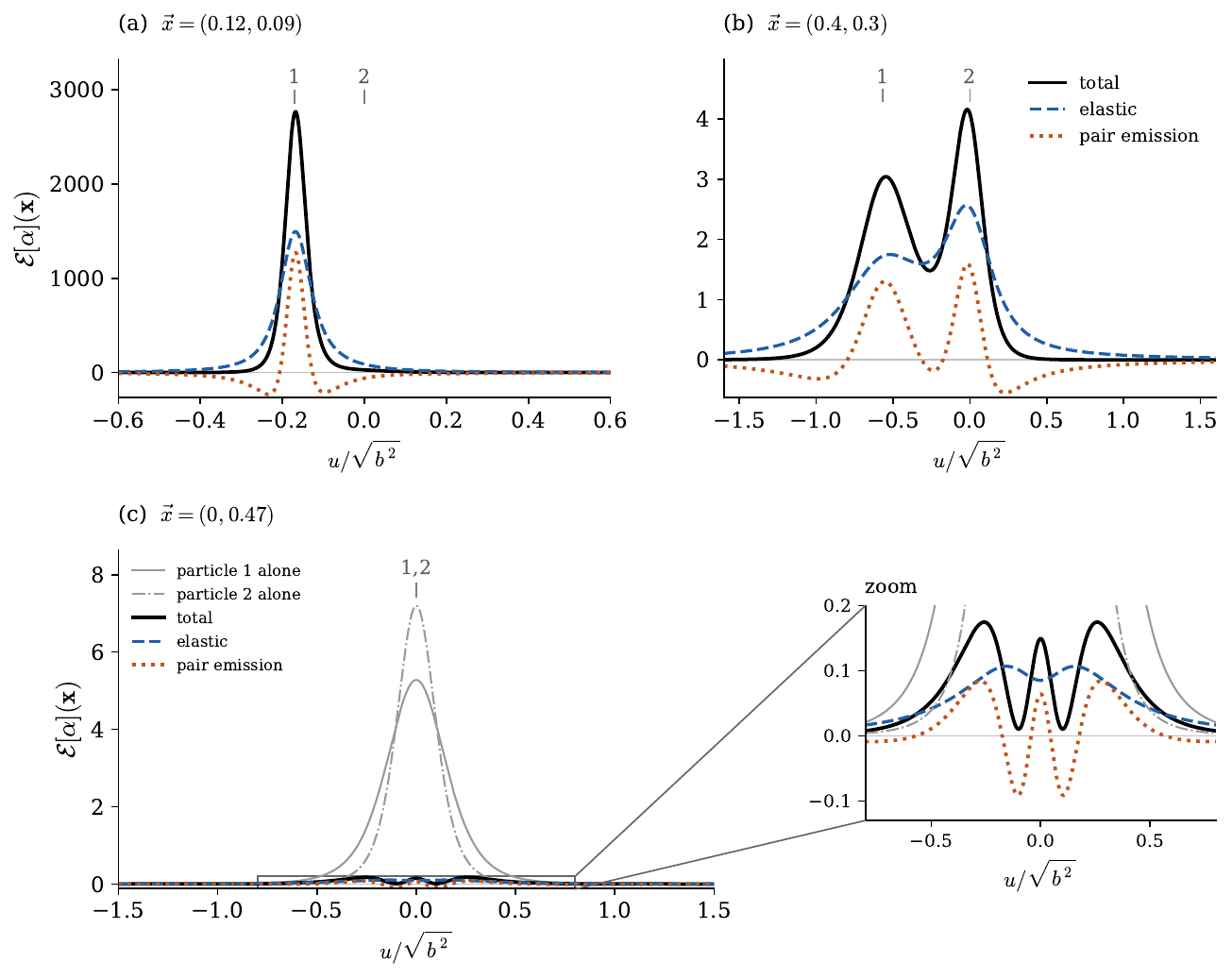}
\caption{Classical detector reading for $\gamma=4$, $m_2=2m_1$ and $e_1=e_2=e$, for three directions $\vec x$ on the sky, in units of $e^6/(256\pi^4m_1^2b^4)$. Particle~2 is at rest, particle~1 moves along the third axis, $v_1=(\gamma,0,0,\gamma\beta)$, and $b=\sqrt{b^2}\,(0,1,0,0)$. Marks~1 and~2 indicate the radiation bursts centered around $u_1=-q\cdot b$ and $u_2=0$.}
\label{fig:sQED}
\end{figure}

Figure~\ref{fig:sQED} displays the classical reading \eqref{LO flux} as a function of retarded time, at fixed $\gamma=4$ and for three different directions $\vec x$ on the sky, illustrating how it depends on the direction of observation through the relative timing, widths $\sqrt{b^2}\,(-q\cdot v_a)/(\gamma\beta)$ and amplitudes of the bursts emitted by the two particles. (a)~Close to the direction of motion of particle~1, its beamed radiation dominates, and the reading consists of a single narrow burst. (b)~At intermediate angles, the bursts emitted by the two particles are resolved in retarded time. (c)~In the plane orthogonal to $\hat b$, the two bursts arrive simultaneously and interfere destructively: the total reading, magnified in the bottom-right panel, carries about $3\%$ of the summed energy of the readings of each particle alone (grey). In all panels, the total reading \eqref{LO flux} is the sum of the elastic and pair-emission parts given in \eqref{LO split} below, and the pair-emission part integrates to zero.

\paragraph{Elastic and pair-emission split.} We just obtained the full classical reading of the detector, but for the purpose of illustrating the general theory developed in previous sections, it is also interesting to perform the split \eqref{E NM} into elastic and pair-emission parts. First, we decompose the waveform \eqref{LO waveform} into positive- and negative-frequency parts following \eqref{A (1)}, i.e.,
\begin{equation}
f^+_\mu(\x)=-\frac{1}{8\pi^2}\sum_\eta \varepsilon^{(\eta)}_\mu(\vec x)\int_0^\infty d\omega\;\omega\,\alpha_\eta\big(\omega q(\vec x)\big)\,e^{-i\omega u}\,,\qquad f^-=(f^+)^*\,.
\end{equation}
These are conveniently expressed as
\begin{equation}
f^\pm=\frac{1}{2}\left(f\mp i\,\mathcal H f\right)\,,
\end{equation}
in terms of the Hilbert transform \cite{King:2009hil1,King:2009hil2} with respect to retarded time,
\begin{equation}
(\mathcal Hf)(u)\equiv\frac1\pi\,{\rm PV}\, \int_{-\infty}^{\infty}du'\,\frac{f(u')}{u-u'}\,.
\end{equation}
Using $\varepsilon^{(\eta)}\cdot\varepsilon^{(\eta')*}=\delta_{\eta\eta'}$ and $\varepsilon^{(\eta)}\cdot\varepsilon^{(\eta')}=\delta_{\eta,-\eta'}$, the first line of \eqref{E NM} with $N_\eta\to\alpha^*_\eta\alpha_\eta$ reduces to $2f^+\cdot f^-$, while the second line with $M_\eta\to\alpha_\eta\alpha_{-\eta}$ reduces to $f^+\cdot f^++f^-\cdot f^-$. 
Therefore we have
\begin{equation}
\label{LO split}
\begin{split}
\cE[\alpha]^{\rm el}&=\frac12\Big(f\cdot f+\mathcal Hf\cdot\mathcal Hf\Big)\,,\\
\cE[\alpha]^{\rm pair}&=\frac12\Big(f\cdot f-\mathcal Hf\cdot\mathcal Hf\Big)\,,
\end{split}
\end{equation}
which add up to \eqref{LO flux}. The elastic part follows from the factorization \eqref{N LO classical} established in Section~\ref{sec:classical}. The pair-emission part, and therefore the total \eqref{LO flux}, rely on the cancellation of non-factorizing terms at $O(e^6)$ assumed earlier. On the other hand, the detector reading integrated over retarded time only involves the elastic part, and reproduces the radiated momentum of \cite{Kosower:2018adc} without further assumption.

Since the Hilbert transform commutes with affine reparametrizations $u\mapsto\lambda u+c$ with $\lambda>0$, $\mathcal Hf$ is obtained from \eqref{LO waveform} by replacing the profiles \eqref{profiles} with their Hilbert transforms. These are elementary, and can be obtained by contour integrals \cite{King:2009hil1,King:2009hil2},
\begin{equation}
\label{Hilbert profiles}
(\mathcal Hg_0)(\tau)=-\frac2\pi\left[\frac{1}{1+\tau^2}-\frac{\tau\;{\rm arcsinh}\,\tau}{(1+\tau^2)^{3/2}}\right],\quad
(\mathcal Hg_1)(\tau)=\frac2\pi\left[\frac{\tau}{1+\tau^2}+\frac{{\rm arcsinh}\,\tau}{(1+\tau^2)^{3/2}}\right].
\end{equation}
The expressions \eqref{LO waveform}, \eqref{LO split} and \eqref{Hilbert profiles} provide the complete leading-order classical detector reading in closed form. The various contributions are illustrated in Figure~\ref{fig:sQED}. Several features are worth emphasizing:
\begin{itemize}
\item The elastic part is manifestly positive semi-definite, while the pair-emission part is not. Only their sum is local in the waveform.

\item Since the Hilbert transform is unitary, $\int du\,\mathcal Hf\cdot\mathcal Hf=\int du\,f\cdot f$, the pair-emission part integrates to zero over retarded time, in agreement with the fact that pair creation and annihilation do not contribute to the radiated momentum \eqref{eq:Kmu}.

\item While the total detector reading is concentrated around the bursts, its elastic and pair-emission parts separately extend further beyond them. At large $|u|$, the Hilbert transform behaves as $(\mathcal Hf)(u)\simeq(\pi u)^{-1}\int du'\,f(u')=(\pi u)^{-1}\Delta A^{(1)}$, with $\Delta A^{(1)}$ the memory \eqref{memory}. Hence
\begin{equation}
\label{LO tails}
\cE[\alpha]^{\rm el}\simeq-\cE[\alpha]^{\rm pair}\simeq\frac{\Delta A^{(1)}\cdot\Delta A^{(1)}}{2\pi^2u^2}\,,\qquad (|u|\to\infty)\,,
\end{equation}
while the total reading \eqref{LO flux} decays as $u^{-4}$. The slow tails of the elastic and pair-emission parts are thus controlled by the memory effect, and cancel in the sum.
\end{itemize}

\paragraph{Comparison with the frequency-domain waveform.} The waveform \eqref{LO waveform} agrees with the leading-order result of \cite{Cristofoli:2021vyo}, obtained there by evaluating the radiation kernel \eqref{radiation kernel} in the frequency domain. To establish this, we Fourier transform \eqref{LO waveform} with respect to retarded time following the conventions set in \eqref{eq:Fourier}. For each particle, we change variables from $u$ to the proper time $\bar s_{0,a}(u)$, and use the integral relations
\begin{equation}
\int_{-\infty}^{\infty} d\tau\,e^{-iz\tau} g_0(\tau)=-2izK_0(|z|)\,,\qquad
\int_{-\infty}^{\infty} d\tau\,e^{-iz\tau} g_1(\tau)=2|z|K_1(|z|)\,,
\end{equation}
where $K_0$ and $K_1$ are modified Bessel functions of the second kind. For positive frequencies $\Omega>0$, this yields
\begin{equation}
\label{waveform frequency}
\begin{split}
\tilde f^\mu(\Omega,\vec x)=\frac{e_1e_2}{8\pi^2\gamma^2\beta^2}\,\Omega\bigg[&\frac{e_1}{m_1}\,e^{i\Omega\, q\cdot b}\,(q\cdot v_1)^2\Big(\gamma\,K_1(z_1)\,\mathcal P^\mu_1(\hat b)+i(\gamma\beta)^{-1}K_0(z_1)\,\mathcal P^\mu_1(v_2)\Big)\\
&-\frac{e_2}{m_2}\,(q\cdot v_2)^2\Big(\gamma\,K_1(z_2)\,\mathcal P^\mu_2(\hat b)-i(\gamma\beta)^{-1}K_0(z_2)\,\mathcal P^\mu_2(v_1)\Big)\bigg]\,,
\end{split}
\end{equation}
with $z_a\equiv\Omega\sqrt{b^2}\,(-q\cdot v_a)/(\gamma\beta)$, while negative frequencies follow from $\tilde f(-\Omega)=\tilde f(\Omega)^*$. The profile functions $g_0$ and $g_1$ are thus traded for the modified Bessel functions $K_0$ and $K_1$, respectively. Since $\Omega\, q^\mu(\vec x)$ is precisely the wavenumber $\bar k^\mu$ of the detected photon, we have $\Omega\,(-q\cdot v_a)=-\bar k\cdot v_a$, and the arguments $z_a$, the phase $e^{i\Omega\, q\cdot b}=e^{i\bar k\cdot b}$ and the polarization structures $\varepsilon\cdot\mathcal P_a$ coincide with those of Eq.~(9.9) in \cite{Cristofoli:2021vyo}.

\subsection{Quantum pair emission at \texorpdfstring{$O(e^4)$}{O(e4)}}
\label{sec:sQED pair}

At $O(e^4)$, the detector reading is entirely given by the exclusive pair emission \eqref{Mexcl LO sQED}, for which there is no classical counterpart. 
This contribution is suppressed by $\hbar/Q^2$ with respect to the classical reading of Section~\ref{sec:sQED classical}. It is therefore a genuine quantum effect, negligible for macroscopic charges $Q^2\gg\hbar$. At weak coupling, $e^2\ll1$, the ordering is reversed, and the time-resolved detector reading is dominated by this term.

Inserting \eqref{Mexcl LO sQED} into \eqref{E NM}, and changing variables to the total frequency $\Omega=\omega_1+\omega_2$ of the pair, at $O(e^4)$ we find
\begin{equation}
\label{E LO sQED}
\langle\cE(\x)\rangle^{(4)}=-\frac{1}{32\pi^4}\,{\rm Im}\,\mathcal F(u,\vec x)\,,\qquad \mathcal F(u,\vec x)\equiv\int_0^\infty d\Omega\;e^{-i\Omega u}\,\Gamma(\Omega,\vec x)\,,
\end{equation}
with
\begin{equation}
\label{G sQED}
\Gamma(\Omega,\vec x)\equiv\int d\Phi_2\big(p_1'p_2';\,p_1+p_2-\Omega q\big)\,e^{ib\cdot\sigma_\perp/\hbar}\mathcal A_{\rm pair}\big(p_1p_2\to p_1'p_2';\Omega q\big)\,,
\end{equation}
written in terms of the frequency-integrated pair amplitude
\begin{equation}
\label{A pair}
\mathcal A_{\rm pair}\big(p_1p_2\to p_1'p_2';\Omega q\big)\equiv\sum_{\eta=\pm}\int_0^\Omega d\omega\,\omega\,(\Omega-\omega)\,\mathcal A_6\big(p_1p_2\to p_1'p_2'\,k_1^\eta k_2^{-\eta}\big)\,,
\end{equation}
with $k_1=\omega q(\vec x)$ and $k_2=(\Omega-\omega) q(\vec x)$.

Some general features can be inferred without explicit evaluation. First, integrating over retarded time sets $\Omega=0$, where $\Gamma$ vanishes, see \eqref{G soft} below. Hence $\int du\,\langle\cE(\x)\rangle^{(4)}=0$, as expected for all pair-emission contributions, and the radiated momentum \eqref{eq:Kmu} receives no contribution at this order. As a consequence, $\langle\cE(\x)\rangle^{(4)}$ is negative over some range of retarded time unless it vanishes identically. Since it is the leading contribution to the detector reading in the coupling expansion, the latter is itself negative there at weak coupling. This is a manifestation at null infinity of the non-positivity of local energy densities in quantum field theory \cite{Epstein:1965zza}, here produced by a simple scattering process. It contrasts with the classical reading \eqref{LO flux transverse}, which is positive semi-definite.

\paragraph{Soft limit and late-time tail.} The behavior of the reading at large $|u|$ is controlled by the low-frequency behavior of $\Gamma(\Omega,\vec x)$. As $\Omega\to0$, both photons of the pair become soft, and the six-point amplitude factorizes at leading order into the four-point amplitude times two soft factors \cite{Low:1958sn,Weinberg:1965nx},
\begin{equation}
\label{A6 soft}
\mathcal A_6\big(p_1p_2\to p_1'p_2'\,k_1^{\eta}k_2^{-\eta}\big)\simeq S^{\eta}(k_1)\,S^{-\eta}(k_2)\,\mathcal A_4\big(p_1p_2\to p_1'p_2'\big)\,,
\end{equation}
with
\begin{equation}
\label{soft factor}
S^{\eta}(k)\equiv\varepsilon^{(\eta)*}_\mu(\vec x)\,S^\mu(k)\,,\qquad S^\mu(k)\equiv\sum_{a=1,2}e_a\left(\frac{p_a^\mu}{p_a\cdot k}-\frac{p_a'^{\,\mu}}{p_a'\cdot k}\right)\,.
\end{equation}
This holds for collinear photons as well, since the seagull contributions are subleading, and the eikonal identity applies to the two orderings of soft emissions on each external leg. The soft factor is homogeneous, $S^\eta(\omega q)=S^\eta(q)/\omega$. The weight $\omega(\Omega-\omega)$ in \eqref{A pair} then exactly compensates the soft poles, and the $\omega$-integral yields
\begin{equation}
\label{G soft}
\Gamma(\Omega,\vec x)=\Omega \int d\Phi_2\big(p_1'p_2';\,p_1+p_2\big)\,e^{ib\cdot\sigma_\perp/\hbar}\,\sum_{\eta=\pm}\big|S^{\eta}(q)\big|^2 \mathcal A_4\big(p_1p_2\to p_1'p_2'\big)+o(\Omega)\,,
\end{equation}
where we used $S^{-\eta}=(S^{\eta})^*$, which follows from $\varepsilon^{(-\eta)*}=\varepsilon^{(\eta)}$ and the reality of $S^\mu$. The soft factor has a direct classical interpretation. Comparing with the second line of \eqref{memory soft factor}, we have $S^\mu(q)=4\pi\,\Delta A^{(1)\mu}$. Using $\sum_\eta\varepsilon^{(\eta)*}_\mu\varepsilon^{(\eta)}_\nu=\sum_i \varepsilon_{i\mu}\varepsilon_{i\nu}=\eta_{\mu\nu}+q_\mu n_\nu+n_\mu q_\nu$ together with $q \cdot \Delta A^{(1)}=0$, we find $\sum_\eta|S^\eta(q)|^2=16\pi^2\,\Delta A^{(1)}\cdot\Delta A^{(1)}$. Fourier transforming back to retarded time, and using $\int_0^\infty d\Omega\,\Omega\,e^{-i\Omega u}=-1/u^2$, at large $|u|$ we obtain 
\begin{equation}
\label{E LO tail}
\langle\cE(\x)\rangle^{(4)}\simeq\frac{1}{2\pi^2u^2}\;{\rm Im}\int d\Phi_2\big(p_1'p_2';p_1+p_2\big)\,e^{ib\cdot\sigma_\perp/\hbar}\,\Delta A^{(1)}\cdot\Delta A^{(1)} \mathcal A_4\big(p_1p_2\to p_1'p_2'\big)\,.
\end{equation}
The late-time tail is therefore controlled by the memory, weighted by the elastic four-point amplitude and Fourier transformed to impact-parameter space. This is the quantum counterpart of the memory-controlled tails \eqref{LO tails} of the classical elastic and pair-emission contributions. Contrary to the latter, this quantum tail is not canceled by another contribution. 

\section{Discussion}
\label{sec:conclusion}

We have shown that resolving the energy flux at null infinity in retarded time, rather than integrating over it, brings in new features: the energy operator is no longer diagonal on momentum eigenstates, its classical limit does not follow from that of the waveform alone, and it is no longer positive. In scattering processes, the local energy detector is sensitive not only to the distribution of radiated quanta, as is the time-integrated detector, but also to their pair correlations, encoded in exclusive and cut combinations of amplitudes with two collinear massless particles. The example of scalar QED illustrates both regimes: the classical reading resolves in retarded time the radiation emitted by each particle, while at weak coupling the reading is dominated by a quantum pair-emission contribution with locally negative energy flux.

The most natural application of this formalism is to gravitational scattering. There, the local energy detector $\cE=\,:N_{\mu\nu}N^{\mu\nu}:$ is the radiative flux term in the Bondi mass-loss formula \cite{Bondi:1962px}, and therefore measures the instantaneous rate at which the system loses mass through gravitational radiation. The analysis of Sections~\ref{sec:detector} and~\ref{sec: one-point} carries over with photons replaced by gravitons. At leading order, the classical reading follows from the leading-order gravitational waveform \cite{Kovacs:1978eu,Jakobsen:2021smu,Mougiakakos:2021ckm}, while the emission of graviton pairs is a quantum effect, suppressed in the classical limit but dominant at weak coupling. Gravity also brings in genuinely new effects, due to its nonlinearity. The gravitational energy flux itself sources the nonlinear memory \cite{Christodoulou:1991cr,Thorne:1992sdb,Georgoudis:2025vkk}, whose build-up in retarded time is therefore governed by the local energy detector. Moreover, the long-range gravitational interactions produce late-time tails in the waveform, which arise both from the logarithmic corrections to the trajectories, as in Section~\ref{sec:sQED classical}, and from the scattering of the radiation off the long-range gravitational field \cite{Sahoo:2018lxl,Alessio:2024onn,Compere:2026vvi}.

More generally, it would be useful to develop the technology needed to evaluate the detector reading explicitly from scattering amplitudes. In Section~\ref{sec:sQED}, the classical reading was obtained from the classical equations of motion, and the quantum pair emission was characterized without explicit evaluation. Beyond leading order, the energy flux of the mean radiation field is determined by the waveform, which is now known at one loop from amplitudes \cite{Brandhuber:2023hhy,Herderschee:2023fxh,Elkhidir:2023dco,Georgoudis:2023lgf,Georgoudis:2023ozp,Georgoudis:2023eke} and has been compared in detail with post-Minkowskian results \cite{Bini:2024rsy}; see also \cite{Jakobsen:2021smu} for a worldline computation in the time domain. The fluctuation contribution instead involves the connected parts of the two-point functions $N_\eta$ and $M_\eta$, which do not reduce to products of waveform amplitudes. Establishing its suppression in the classical limit beyond leading order would make contact with the exponentiation of the S-matrix in the classical regime \cite{Damgaard:2021ipf,DiVecchia:2023frv,Georgoudis:2023lgf}, and with the coherent nature of classical radiation \cite{Britto:2021pud,Cristofoli:2021jas,DiVecchia:2022piu}. 

As noted at the beginning of Section~\ref{sec:detector}, our construction relies on the standard Fock space of asymptotic states, which is not fully adequate in theories with long-range interactions. Scattering processes generically produce a non-vanishing memory, carried by an infinite number of soft quanta, and amplitudes between Fock states are infrared divergent beyond tree level \cite{Weinberg:1965nx}. At the orders considered here, the detector reading is finite, but its memory-controlled tails \eqref{LO tails} and \eqref{E LO tail} show that it is directly sensitive to the soft sector. On the other hand, the time-integrated energy detector is known to be infrared safe: since each quantum is weighted by its energy, soft emissions do not contribute, and virtual infrared divergences cancel against real ones \cite{Sveshnikov:1995vi,Korchemsky:1997sy}. Whether this remains true for the time-resolved detector is an open question, especially given its sensitivity to the memory at late retarded times. If not, a more satisfactory treatment would rely on dressed states \cite{Kulish:1970ut,Kapec:2017tkm,Hannesdottir:2019umk} and similarly dressed time-resolved detectors.

Another natural extension is to multi-point energy correlators, such as the energy-energy correlator $\langle\psi|\cE(\x_1) \cE(\x_2)|\psi\rangle$, which resolve in retarded time the energy correlators of collider physics \cite{Moult:2025nhu}. Since the radiative fields at $\scri^+$ commute for separate points on the sky, local energy detectors placed in different directions commute, and their correlators are well defined without further ordering prescription. Their expectation values in scattering states can be expressed in terms of amplitudes along the same lines as the one-point function, as was recently done for time-integrated energy correlators in perturbative gravity \cite{Herrmann:2024yai}. In the classical limit, the two-point function is expected to factorize into the product of the energy fluxes of the mean radiation field in the two directions, as found for time-integrated detectors in \cite{Gonzo:2020xza}, so that its connected part directly measures the quantum fluctuations of the radiation field \cite{Cristofoli:2021jas}. Time-resolved correlators would thus probe the correlations between radiation bursts reaching different directions at different retarded times, and the departure of the radiation from a coherent state \cite{Britto:2021pud}.

Time-resolved observables also naturally fit the framework of \textit{carrollian holography}, which describes massless scattering in terms of conformal fields living on $\scri$ \cite{Donnay:2022wvx,Bagchi:2022emh,Nguyen:2023miw,Nguyen:2025zhg}. As noted in Section~\ref{sec:detector}, the local energy operator is a carrollian conformal scalar of dimension $\Delta=4$. This opens the possibility of constraining its correlators using carrollian conformal field theory and the corresponding operator product expansion \cite{Nguyen:2025sqk}. Such symmetry-based constraints would be complementary to the explicit evaluation of detector correlators from scattering amplitudes.

More broadly, we hope that time-resolved detectors will provide a useful bridge between the classical waveforms probed by gravitational-wave observations and the quantum correlations of asymptotic observables in gauge theories and gravity.

\section*{Acknowledgments}

I thank Sasha Zhiboedov for stimulating interactions, and especially Jakob Salzer for many useful discussions at the start of this project. I acknowledge the use of Claude Opus 5.5 for cross-checking equations, typesetting and proofreading, and generating figures. This work was supported by an Interuniversity Institute for Nuclear Science (IISN) grant from the F.R.S.-FNRS (Belgium).

\bibliography{bibl}
\bibliographystyle{JHEP}
\end{document}